\documentclass[]{IEEEtran}

\def\mode{0}  

\def\redactionmode{1} 

\def\alttextmode{2} 
\usepackage{adjustbox}              
\usepackage{amsmath}
\usepackage{cite}					
\usepackage{comment}  				

\usepackage{enumitem}				
\usepackage{graphicx}
	\graphicspath{{./figures/}}		
\usepackage{multirow}				
\usepackage{tabularx} 				
\usepackage{threeparttable}
\usepackage[caption=false,font=footnotesize]{subfig}
\usepackage{soul} 					
\usepackage{xargs}    				
\usepackage[svgnames]{xcolor}			

\usepackage{booktabs}
\usepackage{threeparttable}
\usepackage{makecell}
\usepackage{array}
\usepackage{pifont}
\usepackage{graphicx} 

\usepackage{amssymb}
\usepackage{xurl}
\usepackage[hidelinks]{hyperref}
\usepackage[acronym]{glossaries}
\glsdisablehyper
\usepackage{orcidlink}
\usepackage{cleveref}

\newcommand{\cmark}{\ensuremath{\checkmark}}
\newcommand{\xmark}{\ensuremath{\times}}
\newcommand{\pmark}{\ensuremath{\triangle}}

\newcommand{\red}{}
\newcommand{\green}{}
\newcommand{\blue}{}

\newcounter{documentmode}
\includecomment{conf}  	
\newcommand{\setdocmode}{%
  \ifcase\number\value{documentmode}
	\renewcommand{\red}[1]{\color{red}##1\color{black}{}}
	\renewcommand{\green}[1]{\color{Green}##1\color{black}{}}
	\renewcommand{\blue}[1]{\color{blue}##1\color{black}{}}
  \or
    \usepackage{draftwatermark}
	\SetWatermarkScale{1.35}
	\SetWatermarkAngle{56}
	\SetWatermarkLightness{0.9}
	\SetWatermarkHorCenter{0.9\textwidth}
	\SetWatermarkVerCenter{0.7\textheight}
  \or
	\usepackage{draftwatermark}
	\SetWatermarkText{CONFIDENTIAL}
	\SetWatermarkScale{0.67}
	\SetWatermarkAngle{56}
	\SetWatermarkLightness{0.9}
	\SetWatermarkHorCenter{0.6\textwidth}
	\SetWatermarkVerCenter{0.6\textheight}
  \or
	\usepackage{draftwatermark}
	\SetWatermarkText{Pre-Publication}
	\SetWatermarkScale{2.67}
	\SetWatermarkAngle{56}
	\SetWatermarkLightness{0.9}
	\SetWatermarkHorCenter{0.6\textwidth}
	\SetWatermarkVerCenter{0.6\textheight}
  \else
    \excludecomment{conf}
  \fi
}

\if\mode0
\usepackage[prependcaption, textsize=footnotesize]{todonotes}
\else
\usepackage[disable, prependcaption, textsize=footnotesize]{todonotes}

\fi

\setdocmode

\newcounter{redmode}
\includecomment{2Detailed}			
\includecomment{Uncritical}			
\includecomment{2SaveSpace}			
\includecomment{IfMustDelete}			
\newcommand{\redact}{%
  \ifcase\number\value{redmode}
    \includecomment{2Detailed}
    \includecomment{Uncritical}
    \includecomment{2SaveSpace}
    \includecomment{IfMustDelete}
  \or
    \excludecomment{2Detailed}
    \includecomment{Uncritical}
    \includecomment{2SaveSpace}
    \includecomment{IfMustDelete}
  \or
    \excludecomment{2Detailed}
    \excludecomment{Uncritical}
    \includecomment{2SaveSpace}
    \includecomment{IfMustDelete}
  \or
    \excludecomment{2Detailed}
    \excludecomment{Uncritical}
    \excludecomment{2SaveSpace}
    \includecomment{IfMustDelete}
  \or
    \excludecomment{2Detailed}
    \excludecomment{Uncritical}
    \excludecomment{2SaveSpace}
    \excludecomment{IfMustDelete}
  \fi
}
\redact

\newcounter{alttxtmode}
\includecomment{TextA}			
\includecomment{TextB}			
\newcommand{\alttext}{%
  \ifcase\number\value{alttxtmode}
    \includecomment{TextA}
    \includecomment{TextB}
  \or
    \excludecomment{TextA}
    \includecomment{TextB}
  \or
    \includecomment{TextA}
    \excludecomment{TextB}
  \or
    \excludecomment{TextA}
    \excludecomment{TextB}
  \fi
}
\alttext

\newacronym{am}{AM}{Amplitude Modulation}
\newacronym{asd}{ASD}{Autism Spectrum Disorder}
\newacronym{at}{AT}{Adaptive Tracking}
\newacronym{bw}{BW}{Baseline Wanderer}
\newacronym{bpm}{BPM}{Breath per Minute}
\newacronym{bvp}{BVP}{Blood Volume Pulse}
\newacronym{cemd}{CEMD}{Complex Empirical Mode Decomposition}
\newacronym{co}{CO}{Count Origin}
\newacronym{cosf}{TDCO}{Time Domain - Count Origin}
\newacronym{costf}{COSTF}{Count Origin - Smart and Time Fusion}
\newacronym{cwt}{CWT}{Continuous Wavelet Transform}
\newacronym{der}{DER}{Detection Error Rate}
\newacronym{df}{DF}{Dominant Frequency}
\newacronym{dfsf}{SFFDP}{Smart Fusion of Frequency Domain Peak}
\newacronym{dwt}{DWT}{Discrete Wavelet Transform}
\newacronym{ecg}{ECG}{Electrocardiography}
\newacronym{skin_eda}{EDA}{Electrodermal activity} 
\newacronym{eeg}{EEG}{Electroencephalography}
\newacronym{emd}{EMD}{Empirical Mode Decomposition}
\newacronym{emg}{EMG}{Electromyography}
\newacronym{eog}{EOG}{Electrooculogram}
\newacronym{ews}{EWS}{Early Warning Score}
\newacronym{fft}{FFT}{Fast Fourier Transformation}
\newacronym{fm}{FM} {Frequency Modulation}
\newacronym{gsr}{GSR}{Galvanic Skin Response}
\newacronym{hf}{HF}{High Frequency}
\newacronym{hr}{HR}{Heart Rate}
\newacronym{hrv}{HRV}{Heart rate variability}
\newacronym{ibi}{IBI}{Inter beat interval}
\newacronym{ica}{ICA}{Independent Component Analysis}
\newacronym{iir}{IIR}{Infinite Impulse Response}
\newacronym{imf}{IMF}{Intrinsic Mode Function}
\newacronym{knn}{KNN}{k-nearest neighbour}
\newacronym{lda}{LDA}{Linear Discriminant Analysis}
\newacronym{led}{LED}{light emitting diode}
\newacronym{lms}{LMS}{Least Mean Square}
\newacronym{lf}{LF}{low frequency}
\newacronym{ma}{MA}{Movement Artifact}
\newacronym{mad}{MAD}{Mean Absolute Deviation} 
\newacronym{mar}{MAR}{Motion Artifact Removal} 
\newacronym{mimic}{MIMIC}{Multi-parameter Intelligent Monitoring for Intensive Care}
\newacronym{nlms}{NLMS}{Normalized Least Mean Square}
\newacronym{n2n}{N2N}{normal-to-normal}
\newacronym{pd}{PD}{Peak Detection}
\newacronym{pdsf}{TDPD}{Time Domain Peak Detection}
\newacronym{ppe}{PPE}{Peak to Peak Error}
\newacronym{ppg}{PPG}{Photoplethysmography}
\newacronym{ptt}{PTT}{Pulse transit time}
\newacronym{rls}{RLS}{ Recursive Least Square}
\newacronym{rms}{RMS}{ Root Mean Square}
\newacronym{rmse}{RMSE}{Root Mean Square Error}
\newacronym{rr}{RR}{Respiratory Rate}
\newacronym{rrsv}{RRSV}{Repeated Random Sub-Sampling Validation}
\newacronym{sam}{SAM}{Self-Assessment Manikin}
\newacronym{saews}{SA-EWS}{Self-Aware Early Warning Score}
\newacronym{sart}{SART}{sustained attention to response test}
\newacronym{sfu}{SFU}{Smart Fusion}
\newacronym{scl}{SCL}{Skin Conductance Level}
\newacronym{scr}{SCR}{Skin Conductance Response}
\newacronym{sigvm}{SigVM}{Signal Vector Magnitude}
\newacronym{skt}{SKT}{Skin Temperature}
\newacronym{std}{STD}{Standard Deviation }
\newacronym{svd}{SVD}{Singular Value Decomposition }
\newacronym{tfu}{TFU}{Temporal Fusion } 
\newacronym{vfcdm}{VFCDM} {Variable Frequency Complex Demodulation}
\newacronym{whs}{WHS}{Wearable Health-care Systems}

\newacronym{ai}{AI}{Artificial Intelligence}
\newacronym{ann}{ANN}{Artificial Neural Network}
\newacronym{bpn}{BPN}{Back-Propagation Neural Network}
\newacronym{bpnn}{BPNN}{back-propagation neural network}
\newacronym{cart}{CART}{Classification And Regression Tree}
\newacronym{cnn}{CNN}{Convolutional Neural Network}
\newacronym{flop}{FLOP}{Floating Point Operation}
\newacronym{icnn}{ICNN}{Iterative Convolutional Neural Network}
\newacronym{ldf}{LDF}{Linear Discriminant Function}
\newacronym{mcs}{MCS}{Multiple Classifier System}
\newacronym{ml}{ML}{Machine Learning}
\newacronym{nn}{NN}{Neural Network}
\newacronym{nb}{NB}{Naive Bayesian}
\newacronym{rsvm}{RSVM}{Reputation-driven Support Vector Machine }
\newacronym{svm}{SVM}{Support Vector Machine}
\newacronym{ucnn}{$\mu$CNN}{Micro CNN}

\newacronym{brs}{BRS}{Bipolar Resistive Switch-based logic}
\newacronym{cnf}{CNF}{Conjunctive Normal Form}
\newacronym{crs}{CRS}{Complementary Resistive Switch-based logic}
\newacronym{dnf}{DNF}{Disjunctive Normal Form}
\newacronym{fpm}{FPM}{Forward Polarized Memristor}
\newacronym{hfo}{$HfO_x$}{Hafnium Oxide}
\newacronym{hrs}{HRS}{High Resistance State}
\newacronym{imc}{IMC}{In-Memory Computation}
\newacronym{imply}{IMPLY}{Material Implication}
\newacronym{imp}{IMP}{In-Memory Processing}
\newacronym{lim}{LIM}{Logic in Memory}
\newacronym{lrs}{LRS}{Low Resistance State}
\newacronym{ltg}{LTG}{Logic Threshold Gate}
\newacronym{magic}{MAGIC}{Memristor-Aided Logic}
\newacronym{mecoins}{Me-Coin}{Memristor-based Computation In-memory}
\newacronym{pcm}{PCM}{Phase Change Memory}
\newacronym{pim}{PIM}{Processing in Memory}
\newacronym{reram}{ReRAM}{Resistive Random Access Memory}
\newacronym{rpm}{RPM}{Reversely Polarized Memristor}
\newacronym{sdc}{SDC}{Self Directed Channel}
\newacronym{stt}{STT}{Spin Transfer Torque}
\newacronym{tao}{$TaO_x$}{Tantalum Oxide}
\newacronym{tio}{$TiO_2$}{Titanium dioxide}
\newacronym{vteam}{VTEAM}{Voltage-controlled ThrEshold Adaptive Memristor}

\newacronym{aco}{ACO}{Autonomous Cooperating Object}
\newacronym{afdd}{AFDD}{Automated Fault Detection and Diagnostic}
\newacronym{ca}{CA}{Continuous Average}
\newacronym{cah}{CAH}{Context-Aware Health Monitoring}
\newacronym{cam}{CCAM}{Confidence-based Context-Aware condition Monitoring}
\newacronym{csa}{CSA}{Computational Self-Awareness}
\newacronym[plural=DABs,longplural={Discrete Average Blocks}]{dab}{DAB}{Discrete Average Block}
\newacronym[plural=KPNs,longplural={Kahn Process Networks}]{kpn}{KPN}{Kahn Process Networks} 
\newacronym{mape-k}{MAPE-K}{Monitor-Analyze-Plan-Execute over a shared Knowledge}
\newacronym[plural=MoCs,longplural={Models of Computation}]{moc}{MoC}{Model of Computation}
\newacronym{oda}{ODA}{Observe-Decide-Act}
\newacronym{pca}{PCA}{Principal Component Analysis}
\newacronym{rosa}{RoSA}{Research on Self-Awareness}
\newacronym{sa}{SA}{Self-Aware}
\newacronym{saness}{SA}{Self-Awareness}
\newacronym{sahm}{SAHM}{Self-Aware Health Monitoring}
\newacronym{samba}{SAMBA}{Self-Aware health Monitoring and Bio-inspired coordination for distributed Automation systems}
\newacronym{selphys}{SelPhyS}{Self-aware cyber-Physical System}
\newacronym{sh}{SH}{State Handler}
\newacronym{som}{SOM}{Self-Organizing Map}

\newacronym{c-s}{CAS}{Compare-and-Swap}
\newacronym{cps}{CPS}{Cyber-Physical System}
\newacronym{cpps}{CPPS}{Cyber-Physical Production System}
\newacronym{dsr}{DSR}{Down-Sampling Rate}
\newacronym{dum}{DuM}{Device under Monitoring}
\newacronym{es}{ES}{Embedded System}
\newacronym{LD}{LD}{low-discrepancy}
\newacronym{mes}{MES}{Manufacturing Execution System}
\newacronym{sc}{SC}{Stochastic Computing}
\newacronym{sos}{SoS}{System of Systems}
\newacronym{suo}{SuO}{System under Observation}

\newacronym{abi}{ABI}{Application Binary Interface}
\newacronym{adc}{ADC}{Analog-to-Digital Converter}
\newacronym{aes}{AES}{Advanced Encryption Standard}
\newacronym{alu}{ALU}{Arithmetic Logic Unit}
\newacronym{api}{API}{Application Programming Interface}
\newacronym{asic}{ASIC}{Application Specific Integrated Circuit}
\newacronym{asoc}{ASOC}{Autonomic System-on-Chip platform}
\newacronym{axi}{AXI}{Advanced eXtensible Interface Bus}
\newacronym{bram}{BRAM}{Block Random Access Memory}
\newacronym{cdt}{CDT}{C/C++ Development Tooling}
\newacronym{clb}{CLB}{Configuarable Logic Block}
\newacronym{cmos}{CMOS}{Complementary Metal-Oxide Semiconductor}
\newacronym{cp}{CP}{Clock Pulse}
\newacronym{cpi}{CPI}{Cycles Per Instruction}
\newacronym{cpu}{CPU}{Central Processing Unit} 
\newacronym{cpsoc}{CPSoC}{Cyber-Physical System-on-Chip}
\newacronym{cu}{CU}{Compute Unit}
\newacronym{cuda}{CUDA}{Compute Unified Device Architecture}
\newacronym{dac}{DAC}{Digital to Analog Converter}
\newacronym{ddr3}{DDR3}{Double Data Rate}
\newacronym{dff}{DFF}{Data Flip-Flop}
\newacronym{dll}{DLL}{Delay Locked Loop}
\newacronym{dmr}{DMR}{Dual Modular Redundancy}
\newacronym{dram}{DRAM}{Dynamic Random Access Memory}
\newacronym{dsd}{DSD}{Digital Synchronous Detection}
\newacronym{dt}{DigiTime}{}
\newacronym{dvfs}{DVFS}{Dynamic Voltage and Frequency Scaling}
\newacronym{eda}{EDA}{Electronic Design Automation}
\newacronym{fdc}{FDC}{Frequency-to-Digital Converter}
\newacronym{fifo}{FIFO}{First In First Out}
\newacronym{fpga}{FPGA}{Field Programmable Gate Array}
\newacronym{gds}{GDS}{Global Data Share}
\newacronym{gnulgpl}{GNU LGPL}{GNU Lesser General Public Licence} 
\newacronym{gpgpu}{GPGPU}{General Purpose Graphics Processing Unit}
\newacronym{gpr}{GPR}{General Purpose Register}
\newacronym{gpu}{GPU}{Graphics Processing Unit}
\newacronym{gro}{GRO}{Gated Ring Oscillator}
\newacronym{io}{IO}{Input-Output}
\newacronym{hamsoc}{HAMSoC}{Hierarchical Agent Monitoring System-on-Chip}
\newacronym{hdl}{HDL}{Hardware Description Language}
\newacronym{hmp}{HMP}{Heterogeneous Multi-Processor}
\newacronym{ic}{IC}{Integrated Circuit}
\newacronym{icap}{ICAP}{Internal Configuration Access Port}
\newacronym[longplural={Intellectual Properties}]{ip}{IP}{Intellectual Property}
\newacronym{isa}{ISA}{Instruction Set Architecture}
\newacronym{lds}{LDS}{Local Data Share}
\newacronym{lru}{LRU}{Least Recently Used}
\newacronym{lsb}{LSB}{Least-Significant Bit}
\newacronym{lsu}{LSU}{Load Store Unit}
\newacronym{lut}{LUT}{Look Up Table}
\newacronym{mash}{MASH}{Multi-Stage Noise-Shaping}
\newacronym{mems}{MEMS}{Micro-Electro-Mechanical Systems}
\newacronym{miaow}{MIAOW}{Many-core Integrated Accelerator Of deepwater/Wisconsin}
\newacronym{mosfet}{MOSFET}{Metal Oxide Semiconductor Field Effect Transistor}
\newacronym{mpsoc}{MPSoC}{Multi-Processor System-on-Chip}
\newacronym{mshr}{MSHR}{Miss Status Holding/Handling Register}
\newacronym{noc}{NoC}{Network-on-Chip}
\newacronym{opencl}{OpenCL}{Open Computing Language}
\newacronym{ocn}{OCN}{On-Chip Network}
\newacronym{pcb}{PCB}{Printed Circuit Board}
\newacronym{pcie}{PCIe}{Peripheral Component Interconnect Express}
\newacronym{pl}{PL}{Programmable Logic}
\newacronym{pli}{PLI}{Verilog Programming Language Interface}
\newacronym{pll}{PLL}{Phase-Locked Loop}
\newacronym{ps}{PS}{Processing System}
\newacronym{pv}{PV}{Process Variation}
\newacronym{qoe}{QoE}{Quality of Experience}
\newacronym{qos}{QoS}{Quality of Service}
\newacronym{ram}{RAM}{Random Access Memory} 
\newacronym{risc}{RISC}{Reduced Instruction Set Computer}
\newacronym{riscv}{RISC-V}{Reduced Instruction Set Computing - V}
\newacronym{rtl}{RTL}{Register-Transfer Level}
\newacronym{sdk}{SDK}{Software Development Kit}
\newacronym{seec}{SEEC}{SElf-awarE Computing}
\newacronym{sgpr}{SGPR}{Scalar General Purpose Register}
\newacronym{si}{SI}{Southern Island}
\newacronym{simd}{SIMD}{Single Instruction Multiple Data}
\newacronym{simf}{SIMF}{Single Instruction Multiple Floating point}
\newacronym{sm}{SM}{Streaming Multiprocessor}
\newacronym{snr}{SNR}{Signal to Noise Ratio}
\newacronym[plural=SoCs,firstplural=Systems on Chip (SoCs)]{soc}{SoC}{System-on-Chip}
\newacronym{spared}{SPARED}{Self-aware PArtial Reconfiguration architecture for Edge Devices}
\newacronym{spice}{SPICE}{Simulation Program With Integrated Circuit Emphasis}
\newacronym{tad}{TAD}{Time \gls{adc}}
\newacronym[plural=TDCs,longplural={Time-to-Digital Converters}]{tdc}{TDC}{Time-to-Digital Converter}
\newacronym{tq}{TQ}{Time-Quantizer}
\newacronym{uart}{UART}{Universal Asynchronous Receiver/Transmitter}
\newacronym{vcdu}{VCDU}{Voltage Controlled Delay Unit}
\newacronym{vco}{VCO}{Voltage Controlled Oscillator}
\newacronym{vga}{VGA}{Video Graphics Array}
\newacronym{vhdl}{VHDL}{Very High Speed Integrated Circuit Hardware Description Language}
\newacronym{vlsi}{VLSI}{Very Large Scale Integration}
\newacronym{vgpr}{VGPR}{Vector General Purpose Register}
\newacronym{xilffs}{XILFFS}{Generic Fat File System Library}

\newacronym{amd}{AMD}{Advanced Micro Devices}
\newacronym{beol}{BEOL}{Back End Of Line}
\newacronym{cad}{CAD}{Computer-Aided Design}
\newacronym{cas}{CAS}{Circuits and Systems}
\newacronym{dfa}{DFA}{Discriminant Function Analysis} 
\newacronym{eu}{EU}{European Union}
\newacronym{fdd}{FDD}{fault detection and diagnostic}
\newacronym{fefet}{FeFET}{Ferroelectric Field Effect Transistor}
\newacronym{feline}{FeLINe}{FeFET Logic IN mEmory}
\newacronym[plural=FoMs,longplural={Figures of Merit}]{fom}{FoM}{Figure of Merit}
\newacronym{ga}{GA}{Genetic Algorithm}
\newacronym{hipeac}{HiPEAC}{High Performance and Embedded Architecture and Compilation}
\newacronym{hp}{HP}{Hewlett Packard}
\newacronym{hqp}{HQP}{Highly Qualified People}
\newacronym{hvac}{HVAC}{Heating, Ventilation and Air Conditioning}
\newacronym{ibm}{IBM}{International Business Machines corporation}
\newacronym{ict}{ICT}{Institute for Computer Technology}
\newacronym{iot}{IoT}{Internet of Things}
\newacronym{nda}{NDA}{Non-Disclosure Agreement}
\newacronym{nvp}{NVP}{Non-Volatile Processor}
\newacronym{oecd}{OECD}{Organization for Economic Cooperation and Development}
\newacronym{rd}{R\&D}{Research and Development}
\newacronym{rmsdd}{RMSDD}{Root-Mean Square of Successive Differences}
\newacronym{sdnn}{SDNN}{Standard Deviation Normal-to-Normal-Intervals}
\newacronym{soa}{SoA}{State-of-the-Art}
\newacronym{tsmc}{TSMC}{Taiwan Semiconductor Manufacturing Company}
\newacronym{tvlsi}{TVLSI}{Transactions on Very Large Scale Integration}

\newacronym{st}{ST}{Skin Temperature}
\newacronym{bg}{BG}{Blood Glucose}
\newacronym{nir}{NIR}{Near-Infrared}
\newacronym{i2c}{I\textsuperscript{2}C}
{Inter-Integrated Circuit}
\newacronym{mard}{MARD}
{Mean Absolute Relative Difference}
\newacronym{cmrr}{CMRR}{Common Mode Rejection Ratio}

\newacronym{sdnn_}{SDNN}{Standard Deviation of NN Intervals}
\newacronym{rmssd}{RMSSD}{Root Mean Square of Successive Differences}
\newacronym{lfhf}{LF/HF}{Low-Frequency to High-Frequency Ratio}
\newacronym{cgm}{CGM}{Continuous Glucose Monitoring}
\newacronym{bt}{BT}{Body Temperature}
\newacronym{os}{SpO\textsubscript{2}}{Oxygen Saturation}
\newacronym{bp}{BP}{Blood Pressure}
\newacronym{who}{WHO}{World Health Organization}
\newacronym{dl}{DL}{Deep Learning}
\newacronym{fnirs}{fNIRS}{functional near-infrared spectroscopy}
\newacronym{ptt_}{PTT}{Pulse Transit Time}
\newacronym{imu}{IMU}{Inertial Measurement Unit}
\newacronym{mae}{MAE}{Mean Absolute Error}
\newacronym{ble}{BLE}{Bluetooth Low Energy}
\newacronym{stft}{STFT}{Short-Time Fourier Transform}
\newacronym{ans}{ANS}{autonomic nervous system}
\newacronym{copd}{COPD}{Chronic Obstructive Pulmonary Disease }
\newacronym{esd}{ESD}{Electrostatic Discharge}

\newacronym{emg_}{EMG_}{Electromyogram}

\newacronym{fpc}{FPC}{Flexible Printed Circuit}
\newacronym{ssvep}{SSVEP}{Steady-State Visually Evoked Potential}
\newacronym{mape}{MAPE}{Mean Absolute Percentage Error}
\newacronym{lstm}{LSTM}{Long Short-Term Memory}
\newacronym{dct}{DCT}{Discrete Cosine Transform}
\newacronym{ssa}{SSA}{Singular Spectrum Analysis}
\newacronym{gpio}{GPIO}{General-Purpose Input/Outputs}
\newacronym{dsp}{DSP}{Digital Signal Processing}
\newacronym{sip}{SiP}{System in Package}
\newacronym{fpu}{FPU}{Floating Point Unit}
\newacronym{spi}{SPI}{Serial Peripheral Interface}
\newacronym{pwm}{PWM}{Pulse Width Modulation}
\newacronym{pdm}{PDM}{Pulse Density Modulation}
\newacronym{pmic}{PMIC}{Power Management IC}
\newacronym{swd}{SWD}{Serial Wire Debug}
\newacronym{usb}{USB}{Universal Serial Bus}
\newacronym{rld}{RLD}{Right-Leg Drive}
\newacronym{afe}{AFE}{Analog Front-End}
\newacronym{pga}{PGA}{Programmable Gain Amplifier}
\newacronym{sda}{SDA}{Serial Data}
\newacronym{scl_}{SCL}{Serial Clock}
\newacronym{voc}{VOC}{Volatile Organic Compound}
\newacronym{rh}{RH}{Relative Humidity}
\newacronym{i2s}{I\textsuperscript{2}S}{Inter-IC Sound}
\newacronym{phy}{PHY}{Physical Layer}
\newacronym{pfm}{PFM}{Pulse Frequency Modulation}
\newacronym{pmoled}{PMOLED}{Passive-Matrix Organic Light-Emitting Diode}
\newacronym{sps}{SPS}{Samples Per Second}
\newacronym{vcm}{VCM}{Common-Mode Voltage}

\newacronym{ffc}{FFC}{Flat Flexible Cable}
\newacronym{rtos}{RTOS}{Real-Time Operating System}
\newacronym{hal}{HAL}{Hardware Abstraction Layer}
\newacronym{gatt}{GATT}{Generic Attribute Profile}
\newacronym{hmi}{HMI}{Human--Machine Interface}
\newacronym{ui}{UI}{User Interface}
\newacronym{fir}{FIR}{Finite Impulse Response}
\newacronym{pmu}{PMU}{Power Measurement/Management Unit}

\newacronym{ap}{AP}{Anteroposterior}
\newacronym{ml_}{ML}{Mediolateral}
\newacronym{rq}{RQ}{Research Question}
\newacronym{sd}{SD}{Standard Deviation}
\newacronym{dfu}{DFU}{Device Firmware Update}
\newacronym{wban}{WBAN}{Wireless Body Area Network}
\newacronym{nirs}{NIRS}{Near-Infrared Spectroscopy}
\newacronym{ac}{AC}{Alternating Current}
\newacronym{dc}{DC}{Direct Current}
\newacronym{loso}{LOSO}{Leave One Subject Out}
\newacronym{pat}{PAT}{Pulse Arrival Time}
\newacronym{rem}{REM}{Rapid Eye Movement}
\newacronym{acc}{ACC}{Acceleration}
\newacronym{bci}{BCI}{Brain Computer Interface}
\newacronym{ti}{TI}{Texas Instruments, Dallas, TX, USA}
\newacronym{ad}{AD}{Analog Devices, Wilmington, MA, USA}
\newacronym{bpm_}{bpm}{Beat Per Minute}
\newacronym{rmad}{Relative Median Absolute Deviation}{RMAD}

\begin{document}
\title{Wink: An Open-Source Reconfigurable Modular Wearable Platform for Multisite Health Monitoring}
\author{Soheil Khooyooz\,\orcidlink{0009-0003-0773-8403}, Graduate Student Member, IEEE,
Jacque Wernicke\,\orcidlink{0009-0003-3157-1279}
, Chibueze Elesulam Peter\,\orcidlink{0000-0002-2360-5171}
, \\
Moritz Jakob,
Mostafa Haghi\,\orcidlink{0000-0001-8966-0176},  
Member, IEEE,
Nima Taherinejad\,\orcidlink{0000-0002-1295-0332}, Member, IEEE}

%
%







\maketitle
\begin{abstract}
Wearable healthcare systems are emerging as promising tools for the future of healthcare, enabling the monitoring of health parameters beyond episodic measurements in healthcare facilities.
However, available solutions for customers and researchers face several challenges. This includes costs, licensing limitations, access to raw data, robustness, compactness, comfort, extended and multisite wearability, configurability, and extensibility. In this paper, we introduce Wink (Wearable Link), an open-source modular, reconfigurable wearable platform featuring 
interchangeable plug-and-play sensing, actuation, power and processing modules, as well as a plug-and-play software lab, i.e., an Android application for configuration, signal processing, visualization, and recording. Its permissive license and open-source ecosystem promote transparency, reproducibility, rapid prototyping and lower barriers to adoption for researchers and end-users, giving them full control over their data, software, and hardware. 
While application-specific designs limit hardware reuse and adaptability, increase manufacturing costs and resource demands, our plug-and-play software and hardware turn Wink into a lego-land for wearable healthcare. We evaluated five wearable configurations across four representative use cases, leading to high usability of collected data and accuracy of measurements. Our experiments demonstrate Wink's versatility as a reconfigurable, extensible, reusable platform supporting multimodal health monitoring with high accuracy and reliability, accelerating wearable healthcare research, development, and adoption.
\end{abstract}

\begin{figure}[h]
    \centering
    \vspace{-1mm}
    \includegraphics[width=0.47\textwidth]{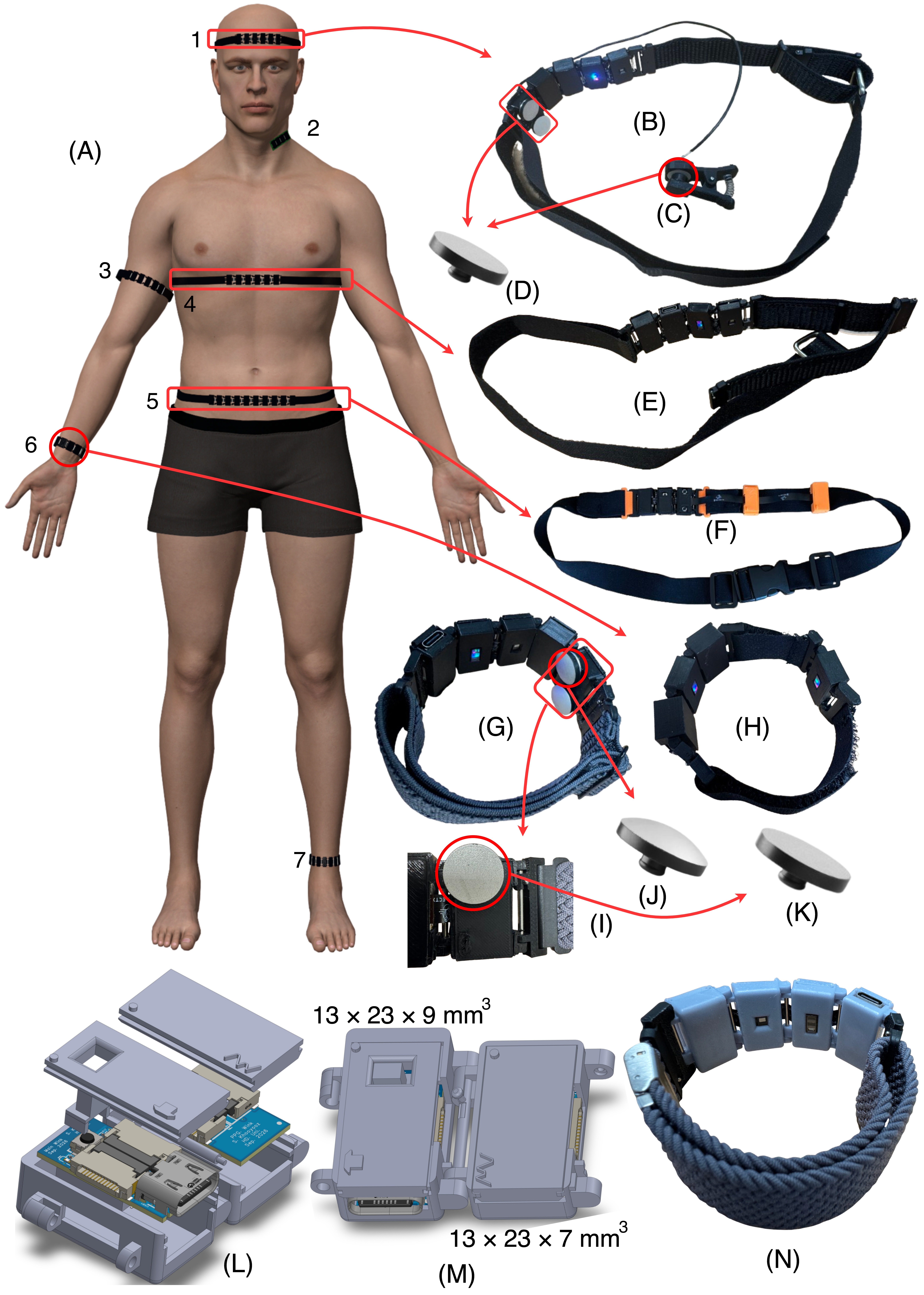}
    \caption{Wink deployment sites and wearable configurations.
    (A) Potential sites include the (1) head, (2) neck, (3) upper
    arm, (4) chest, (5) waist, (6) wrist, and (7) ankle.
    (B) Headband. (C) Earlobe reference electrode for
    \glsentryshort{eeg} recording at Fpz.
    (D, J, K) Flat and dome-shaped Datwyler dry electrodes for
    biopotential and \glsentryshort{skin_eda} measurements.
    (E) Chestband. (F) Waistband for vibrotactile trunk tilt feedback.
    (G) Wristband. (H) Dual-site \glsentryshort{ppg} wristband.
    (I) Outward-facing wrist \glsentryshort{ecg} electrode for
    contact with a fingertip of the opposite hand.
    (L) Exploded view of a Wink housing.
    (M) Two interconnected Winks.
    (N) Wristband with resin-printed housings.}
    \label{fig:wink_deployment}
\vspace{-5mm}    
\end{figure}

\glsresetall

\section{Introduction}
Wearable systems enable monitoring of  physiological, psychological,
behavioral, and environmental parameters simultaneously during daily
life~\cite{haghi2021wearable,tegegne2026wearable}. Physiological measurements
taken outside the clinic are hard to interpret without this context. The
same rise in heart rate can reflect exercise, heat, or stress. 
Extending
health monitoring beyond clinical settings aligns with
United Nations Sustainable Development Goal~3, which promotes
health and well-being for people of all ages.

A single sensing modality provides only a partial view
of an individual's health status. Stress is a multifaceted phenomenon that can manifest through changes in cardiac activity, peripheral
circulation, and sweating \cite{awada2023new}. Since these responses are
also influenced by physical activity and environmental
conditions, no single response reliably identifies
mental stress in isolation \cite{pei2026quantitative}. Each sensing modality captures
a different aspect of this phenomenon. \gls{ecg} records
cardiac electrical activity, \gls{ppg} reflects pulsatile
changes in peripheral blood volume, and \gls{skin_eda}
indicates sympathetic activity associated with sweat
gland activation~\cite{posada2020innovations}.
Accelerometry and environmental temperature measurements
provide complementary context for interpreting these
responses. Accelerometry can also help identify motion
artifacts in \gls{ppg}~\cite{fine2021}.

Simultaneous acquisition enables systematic comparisons
across modalities and anatomical sites under the same
conditions. Temporal synchronization further allows
the extraction of features spanning multiple modalities,
such as pulse arrival time from \gls{ecg} and \gls{ppg}~\cite{frey2026biogap}. Combining complementary
physiological and contextual information through
multimodal fusion can improve the interpretation of
complex health-related responses in daily life.

The choice of sensing modalities and their anatomical
placement depends on the parameters and events of interest.
In adults with insulin-treated diabetes,
Mendez et al.~\cite{mendez2025toward} reported higher heart
rates and more activity on nights with hypoglycemia,
especially during early sleep. Sleep staging based on
\gls{ppg} and accelerometry requires time-aligned pulse and
motion signals across successive epochs throughout the
night~\cite{liu2023sleep}. Acoustic recordings help separate coughs from snores and supplement posture and movement data collected during sleep~\cite{chang2018sleepguard}.
Evaluating prolonged monitoring therefore requires assessing
recording continuity and the fraction of usable data
alongside estimation error~\cite{rehman2024}.

Combining modalities imposes different requirements on sensor
placement, analog front ends, sampling rates, and skin contact.
Forehead \gls{eeg} requires stable electrode contact, while
the \gls{ppg} waveform depends on anatomical site, wavelength,
and sensor--skin contact~\cite{hartmann2019,fallow2013,scardulla2020}.
Monolithic wearables typically integrate sensors and processing
electronics on a single \gls{pcb}, fixing the relative positions
of the board-mounted sensors.
Adding or replacing a sensor
may require redesigning the board~\cite{wang2026reusable}. Fixed
configurations can also leave users wearing components that
a given application does not require~\cite{salami2026senswear}.

Hardware modularity allows exchanging or repositioning of
sensors while reusing the processing and power
circuitry~\cite{wang2026reusable,najafi2024versasens,lin2025modular}. In multisite studies, using the same sensor design at each location helps separate the effects of anatomical placement
from differences in sensing hardware.

Studies of nocturnal cough could employ a microphone,
whereas pulse monitoring can be performed without it.
Adding actuators enables closed-loop applications such as vibrotactile feedback on trunk
tilt~\cite{Lee2012BalanceTrainer,Anctil2022VibrotactileFeedback}.

Open-source hardware and software facilitate rapid prototyping,
enable studies to be extended within a consistent experimental
setup, and make signal acquisition and processing transparent.
Access to raw data further supports reproducible analyses
and independent algorithm evaluation~\cite{roddiger2025openearable,hack2026biocoin}. Some commercial wearables restrict access to raw signals
or firmware, which can hinder independent verification of
proprietary processing~\cite{salami2026senswear}. 

We developed Wink (\textbf{W}earable L\textbf{ink}), an
open-source wearable platform that combines hardware
modularity with runtime reconfiguration. Interchangeable
modules, called Winks, share a 12-line bus. Researchers can
change the number, type, and placement of sensors and actuators
while retaining a common controller and software interface.
The Android application lets users adjust sampling rates,
LED currents, and amplifier gains without reflashing the
firmware. It also supports real-time visualization, actuator
control, and local recording and export of raw data. Each
device timestamps data using its own clock to support offline
alignment across devices.

We evaluated five configurations
(Fig.~\ref{fig:wink_deployment}(B) and~(E)--(H)) in four studies.
First, we compared estimation error and data usability for
\gls{hr} and \gls{rr} across the head, chest, and wrist at rest
and assessed blink detection from single-channel \gls{eeg}.
Second, we
compared volar and dorsal wrist \gls{ppg} at four wavelengths
while varying band tightness, forearm orientation, and arm
support. Third, we evaluated vibrotactile trunk tilt
feedback during tandem stance and box handling. Finally, we examined the continuity and usability of simultaneous
wrist and chest recordings across three free-living sessions
covering daily activities and overnight sleep.

\section{Related Works}
Table~\ref{tab:sota_platforms} compares Wink with selected
research and commercial wearable platforms for biosignal
acquisition, considering hardware modularity, extensibility,
multimodality, hardware/software configurability,
open-source availability, multisite wearability, and
experimental evaluation.

\vspace{-3mm}
\subsection{Research Wearable Platforms}
M3BA~\cite{von2016m3ba} combined synchronized \gls{eeg} and
\gls{nirs} acquisition with triaxial accelerometry. However,
its relatively large module dimensions may constrain compact
multisite deployment and prolonged wearability. More recent
modular platforms also support on-device \gls{ai}.
VersaSens~\cite{najafi2024versasens} uses separate sensor,
processor, and coprocessor modules for applications including
cough monitoring, heartbeat classification, and seizure
detection. The latter two applications were evaluated using
existing datasets, limiting conclusions about signal quality
during wear. Frey et al.~\cite{frey2026biogap} demonstrated
BioGAP-Ultra as an \gls{eeg}--\gls{ppg} headband, an
\gls{emg} sleeve, and an \gls{ecg}--\gls{ppg} chestband.
Its mobile application supports runtime configuration and
access to raw signals. Evaluation was conducted under
controlled conditions.

Platforms with dedicated form factors include
OmniRing~\cite{zhou2023one}, which records finger \gls{ppg}
and tracks finger motion using inertial sensors, and
OpenEarable~2.0~\cite{roddiger2025openearable}, which integrates
acoustic, optical, and inertial sensing at the ear.
Both platforms were evaluated across multiple use cases,
including assessments of wearer comfort alongside sensing
performance.
Hardware reuse takes several forms. In MAS, Wang
et al.~\cite{wang2026reusable} paired reusable digital
electronics with interchangeable analog front ends and
sensors. They estimated lower manufacturing emissions than
for comparable monolithic designs. However, all six on-body
use cases involved a single participant.
Biocoin~\cite{hack2026biocoin} combines reusable readout
electronics with a disposable skin patch and uses
iontophoresis to collect biofluids.
Lin et al.~\cite{lin2025modular} connected different sensing
modules to a common base to measure sweat electrolytes,
biopotentials, and motion at multiple body sites.
Salami et al.~\cite{salami2026senswear} developed SensWear,
which supports interchangeable sensing and haptic feedback
modules in ring and wristband configurations. They reported
no sample loss in three 10-min streaming trials, while
physiological evaluation focused on resting \gls{hr}
estimation from finger \gls{ppg}.

\vspace{-4mm}
\subsection{Commercial Wearable Platforms}
Empatica EmbracePlus~\cite{empatica_embraceplus} provides
predefined sensing configurations and access to raw wrist
\gls{ppg}, \gls{skin_eda}, acceleration, and skin temperature
data through the Empatica Cloud.
The biosignalsplux system~\cite{Plux} connects external
sensors to a common acquisition unit and uses OpenSignals
for automatic sensor identification and synchronized recording.
Consensys supports sensor selection, sampling-rate
configuration, and data recording with
Shimmer3R~\cite{Shimmer}. Shimmer also publishes the
device firmware. 
\subsection{Summary and Research Gap}
\vspace{-2mm}
As summarized in Table~\ref{tab:sota_platforms}, few existing
platforms combine open-source hardware and software,
plug-and-play modularity, runtime configurability, and
multisite wearability. Furthermore, reported evaluations
vary considerably in their scope and deployment conditions.
Even a complete data stream can contain intervals in which
motion obscures the pulse waveform~\cite{fine2021}, while
low estimation errors alone reveal little about the fraction
of usable data. Wink addresses these limitations through
a common reconfigurable architecture evaluated across
multiple anatomical sites and applications, with recording
continuity and signal usability assessed alongside
\gls{hr} and \gls{rr} estimation errors.
\begin{table*}[!t]
\centering
\caption{Comparison of the Wink platform with existing research and commercial wearable platforms}
\label{tab:sota_platforms}
\scriptsize

\renewcommand{\arraystretch}{1.08}
\setlength{\tabcolsep}{2.6pt}

\let\originalcmark\cmark
\let\originalxmark\xmark
\let\originalpmark\pmark
\renewcommand{\cmark}{\scalebox{1.4}{\originalcmark}}
\renewcommand{\xmark}{\scalebox{1.4}{\originalxmark}}
\renewcommand{\pmark}{\scalebox{1.4}{\originalpmark}}
\begin{threeparttable}
\begin{tabular*}{\textwidth}{@{\extracolsep{\fill}}
  >{\raggedright\arraybackslash}m{0.164\textwidth}
  cccccc
  >{\centering\arraybackslash}m{0.098\textwidth}
  cc@{}}
\toprule
\textbf{Platform} &
\textbf{Modularity} &
\textbf{Extensibility} &
\textbf{Multimodality} &
\makecell{\textbf{Sensors/}\\\textbf{Actuators}} &
\makecell{\textbf{Free-Living}\\\textbf{Wearability}} &
\makecell{\textbf{HW/SW}\\\textbf{Configurability}} &
\makecell{\textbf{Use\,Cases/}\\\textbf{Subjects}} &
\textbf{Open-source} &
\makecell{\textbf{Multisite}\\\textbf{Wearability}\\\textbf{(Form Factor)}} \\
\midrule
\multicolumn{10}{@{}l}{\textit{\textbf{Research Platforms}}} \\
\midrule

BioGAP-Ultra~\cite{frey2026biogap} &
\cmark & \cmark & \cmark & 4/0 &
\xmark & Plug-in/Hybrid & \makecell{3/7\\(n=1,3,3)} & \cmark &
\makecell{\pmark\,(fixed forms)} \\
\addlinespace[3pt]

VersaSens~\cite{najafi2024versasens} &
\cmark & \cmark & \cmark & 6/0 &
\xmark & Plug-and-Play/Hybrid & \makecell{Existing\\datasets only} & \cmark &
\makecell{\pmark\,(fixed forms)} \\
\addlinespace[3pt]

SensWear~\cite{salami2026senswear} &
\cmark & \cmark & \cmark & 4/1 &
\cmark & Plug-in/Hybrid & 1/1 & \cmark &
\makecell{\pmark\,(ring, wrist)} \\
\addlinespace[3pt]

MAS Wearable \cite{wang2026reusable} &
\cmark & - & \pmark & 2/0 &
\pmark & Plug-in/- & 6/1 & - &
\makecell{\cmark\,(skin patches)} \\
\addlinespace[3pt]

OpenEarable 2.0~\cite{roddiger2025openearable} &
\xmark & \cmark & \cmark & 6/1 &
\cmark & Fixed/Runtime & \makecell{3/30\\(n=8,12,10)} & \cmark &
\makecell{\xmark\,(earphones)} \\
\addlinespace[3pt]

Biocoin~\cite{hack2026biocoin} &
\xmark & \cmark & \cmark & 1/1 &
\cmark & Patch/Runtime & Bench test only & \cmark &
\makecell{\cmark\,(skin patch)} \\
\addlinespace[3pt]

OmniRing~\cite{zhou2023one} &
\xmark & \pmark & \xmark & 2/0 &
\cmark & Fixed/- & \makecell{2/24\\(n=12,12)} & \cmark &
\makecell{\xmark\,(ring)} \\

\midrule
\multicolumn{10}{@{}l}{\textit{\textbf{Commercial Platforms}}} \\
\midrule[0.6pt]

Empatica (EmbracePlus)~\cite{empatica_embraceplus} &
\xmark & \xmark & \cmark & 4/1 &
\cmark & Fixed/Preset & - & \xmark &
\makecell{\xmark\,(wristband)} \\
\addlinespace[3pt]

Biosignalsplux \cite{Plux} &
\xmark & \xmark & \cmark & Varies &
\xmark & Plug-and-Play/Runtime & - & \xmark &
\makecell{\pmark\,(fixed forms)} \\
\addlinespace[3pt]

Shimmer3R~\cite{Shimmer} &
\xmark & \pmark & \cmark & Varies &
\pmark &  Plug-in/Runtime & - & \pmark &
\makecell{\pmark\,(fixed forms)} \\

\midrule[1.2pt]

\textbf{Wink (This work)} &
\cmark & \cmark & \cmark & \textbf{7/1} &
\cmark & Plug-and-play/Runtime & \makecell{4/34\\(n=12,8,12,2)} & \cmark &
\makecell{\textbf{\cmark}\,(\textbf{Multisite})} \\

\bottomrule
\end{tabular*}

\vspace{0.5mm}
\begin{tablenotes}[flushleft]
\footnotesize
\item[] \cmark: Supported;
\xmark: Not supported;
\pmark: Partially supported;
--: Not verified;
\textbf{Extensibility}: The ability to integrate new sensors and
functionalities without major architectural changes;
\textbf{Multimodality}: The ability to acquire synchronized data
across multiple sensing modalities, rather than merely
supporting different modalities;
\textbf{Sensors/Actuators} denotes the number of distinct
sensing components and actuator types, excluding repeated
components, status indicators, user-input buttons, and
power-monitoring circuits;
\textbf{Free-Living Wearability}: The ability to support prolonged
use beyond controlled experimental settings;
\textbf{HW/SW Configurability}:
Hardware is fixed (Fixed), supports interchangeable
modules (Plug-in), or automatically recognizes modules
without firmware modification (Plug-and-play).
Software configuration requires recompilation (Build),
allows runtime adjustments (Runtime), combines both
(Hybrid), or offers predefined settings (Preset).
\textbf{Use\,Cases/Subjects}: Number of experimental
protocols involving newly collected on-body sensor data, with participant counts reported per protocol.
Repeated trials, bench tests, and evaluations using
existing datasets are excluded.
\vspace{-1mm}
\end{tablenotes}
\end{threeparttable}
\end{table*}

\begin{table}[h]
\centering
\caption{Overview of Wink modules, key components, bus utilization,
and functionality. All modules have access to the power bus.}
\label{tab:wink_overview}
\footnotesize
\setlength{\tabcolsep}{2.5pt}
\renewcommand{\arraystretch}{1.2}

\begin{tabularx}{\columnwidth}{
    @{}
    >{\raggedright\arraybackslash}p{0.17\columnwidth}
    >{\raggedright\arraybackslash}p{0.28\columnwidth}
    >{\raggedright\arraybackslash}p{0.19\columnwidth}
    >{\raggedright\arraybackslash}X
    @{}
}
\toprule
\textbf{Wink} &
\textbf{Components} &
\textbf{Bus Lines} &
\textbf{Function} \\
\midrule

Main &
NORA-B126, BQ25186, INA236, LDFM33PVR &
\gls{i2c}, \gls{spi}, \glspl{gpio} &
Processing, power management, \gls{ble} \\

Battery--Motion &
95-mAh Li-Po, MPU6050 &
\gls{i2c} &
Power supply, motion sensing \\

\gls{eeg}--\gls{ecg} &
ADS1291, TCAL9538 &
\gls{spi}, \gls{i2c}, GPIO\_3 &
Biopotential acquisition \\

\gls{ppg} &
MAX86916, MCP1640 &
\gls{i2c} &
Multi-wavelength optical sensing \\

\gls{skin_eda}--\gls{ecg} &
MAX30001G, TCAL9538, TPS7A20, ASEK &
\gls{spi}, \gls{i2c}, GPIO\_{1,2} &
BioZ and cardiac sensing \\

Environmental &
BME680, MLX90632 &
\gls{i2c} &
Temperature, humidity, pressure, gas \\

Microphone &
SPH0645LM4H-B-8 &
\gls{i2s}, GPIO\_{1,2,3} &
Audio acquisition \\

Haptic &
PCF8574, motor, LEDs, buttons &
\gls{i2c} &
Feedback, user input \\

Memory--Display &
SD-NAND, SH1107, TCAL9538, LTC3459 &
\gls{spi}, \gls{i2c}, GPIO\_{1,2} &
Data storage, visual feedback \\

Breakout &
-- &
All exposed \glspl{gpio} &
Prototyping, debugging \\
\bottomrule
\end{tabularx}
\vspace{-1mm}
\end{table}

\vspace{-2mm}
\section{System Design}
\begin{figure*}[!t]
    \vspace{-3mm}
    \centering
    \includegraphics[width=\textwidth]{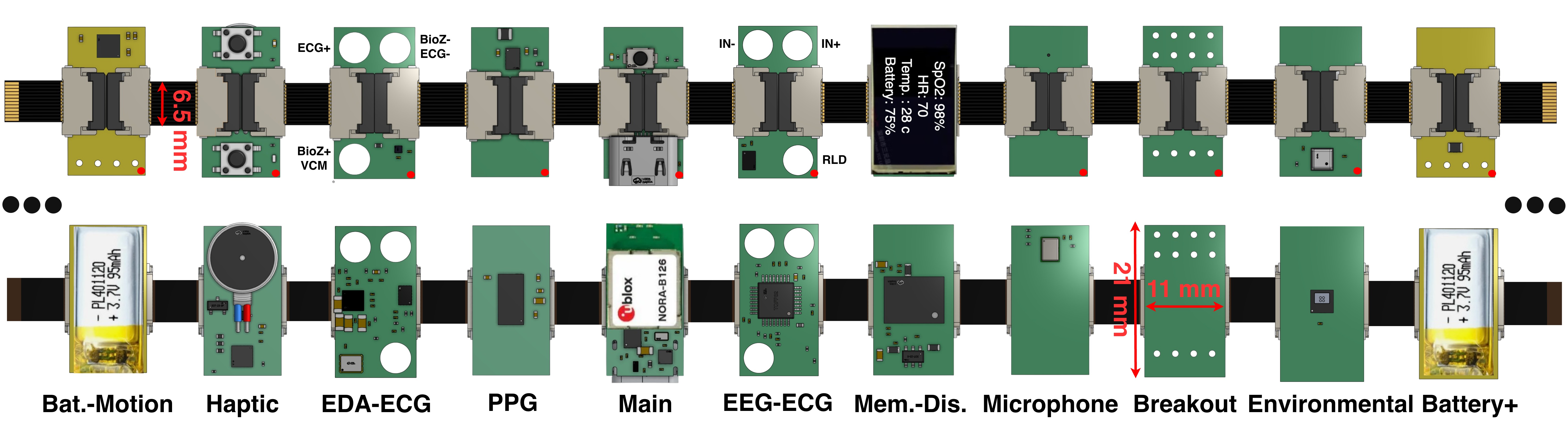}
    \caption{Interconnected Winks viewed from the connector side (top)
    and the reverse side (bottom).}
    \label{fig:connected_winks}
\end{figure*}

The Wink platform combines interchangeable modules, called Winks
(Fig.~\ref{fig:connected_winks}), with embedded firmware and an
Android application for configuration, data acquisition, and
actuator control.
\vspace{-3mm}
\subsection{Hardware}
\begin{figure}[!t]
\vspace{-5mm}
    \centering
    \includegraphics[width=0.9\columnwidth]{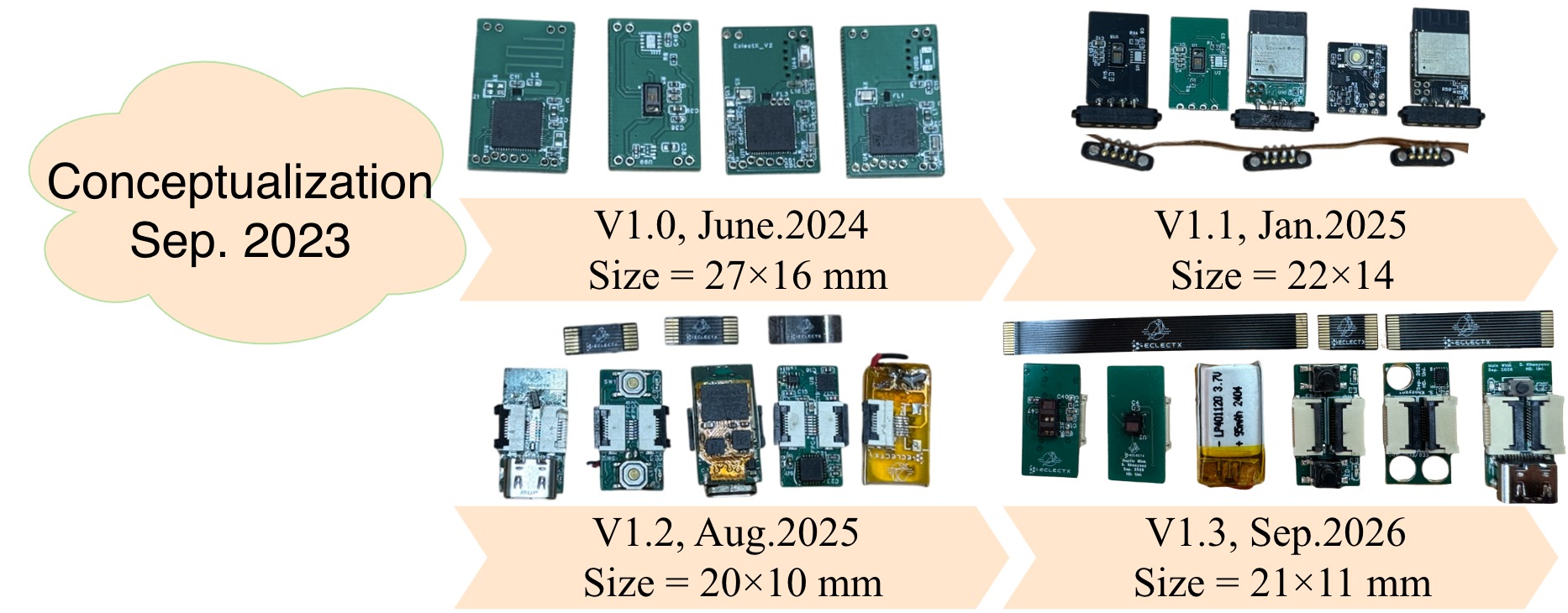}
    \vspace{-3mm}
    \caption{Selected Wink prototypes showing changes in board dimensions
    and interconnections from June 2024 to September 2026.}
    \label{fig:evolution_time}
    \vspace{-1mm}
\end{figure}

\begin{figure}[!t]
\vspace{-4mm}
    \centering
    \includegraphics[width=.95\columnwidth]{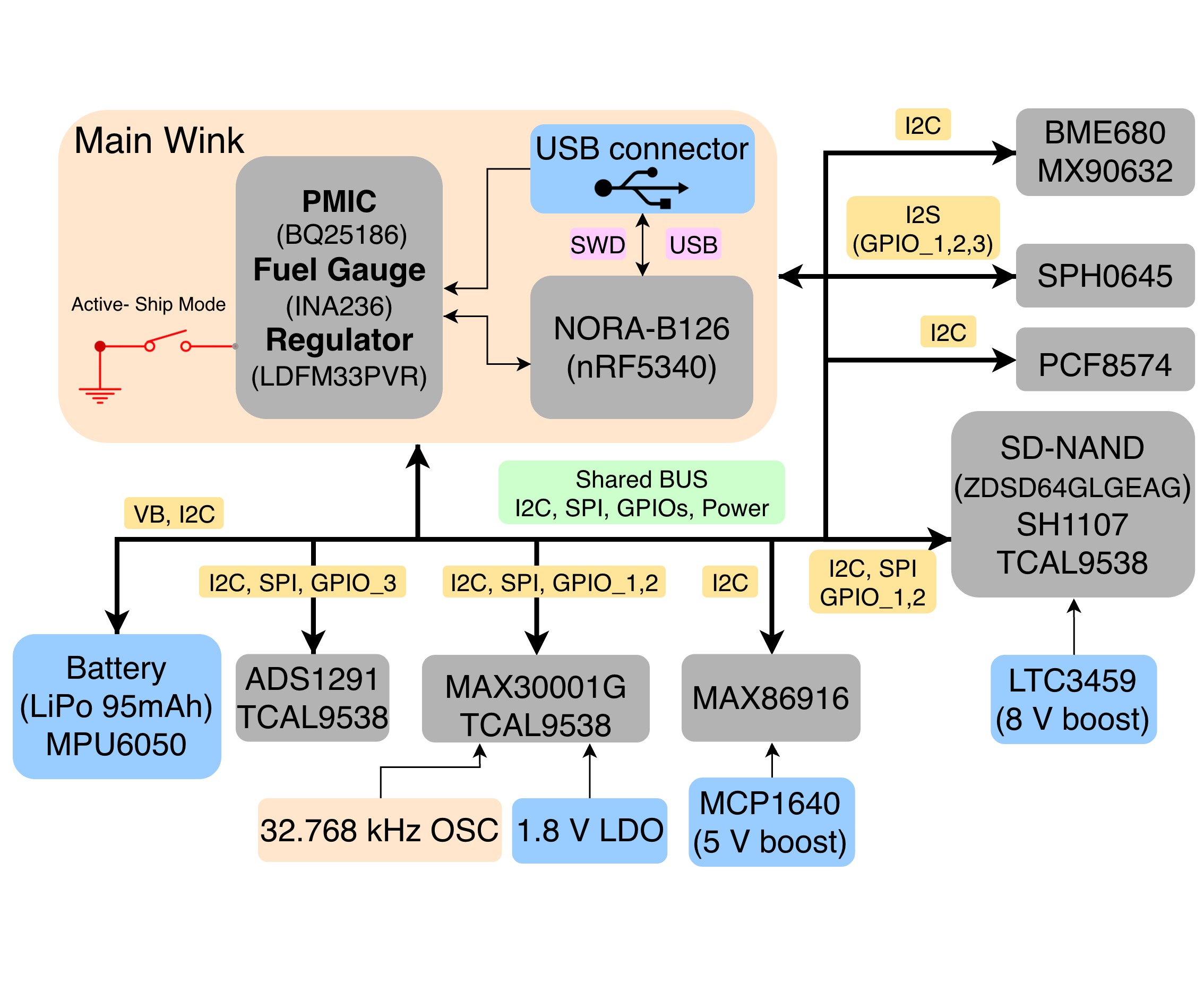}
    \vspace{-10mm}
    \caption{Wink hardware architecture. Yellow labels identify the
    shared bus lines used by each module.}
    \label{fig:wink_block_diagram}
    \vspace{-5mm}
\end{figure}

\begin{figure*}[!t]
    \centering
    \includegraphics[width=\textwidth]{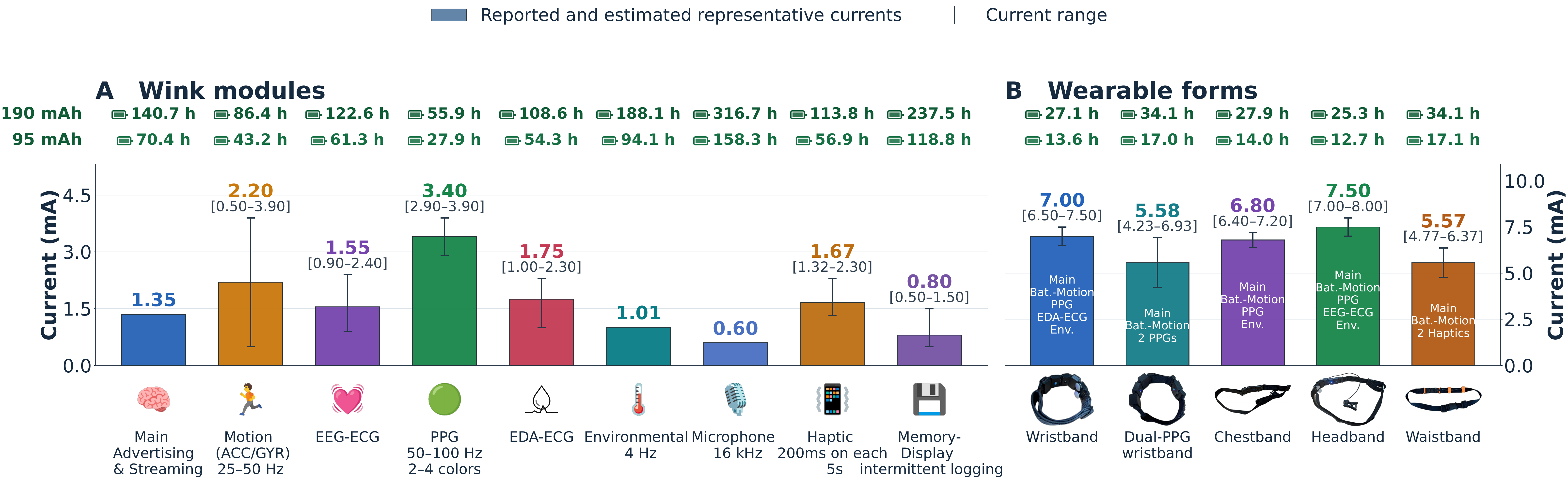}
    \caption{Current consumption and estimated runtime for (A) individual
    Winks and (B) five wearable configurations. Bars show representative
    currents, whiskers indicate operating ranges, and battery icons show
    estimated runtimes for 95 and 190\,mAh batteries.}
    \label{fig:wink_current_battery_life}
    \vspace{-3mm}
\end{figure*}

The Main Wink manages power, coordinates data acquisition, and
controls the connected modules in each wearable configuration.
Standardized electrical and mechanical interfaces 
allow selecting and arranging Winks according to the sensing requirements,
anatomical site, and power budget of each application.
Table~\ref{tab:wink_overview} summarizes the key components,
bus line assignments, and functions of each Wink. The headband, chestband, and wristband
(Fig.~\ref{fig:wink_deployment}(B), (E), and~(G)) share the Main,

Battery--Motion, \gls{ppg}, and Environmental Winks. The headband
adds an \gls{eeg}--\gls{ecg} Wink, and the wristband adds an
\gls{skin_eda}--\gls{ecg} Wink.
A single wearable can also incorporate multiple Winks of the
same type, provided that they are assigned distinct addresses
on the shared communication bus. The dual-site wristband
(Fig.~\ref{fig:wink_deployment}(H)) uses two \gls{ppg} Winks
to record simultaneously from the volar and dorsal sides
of the wrist. 
The waistband (Fig.~\ref{fig:wink_deployment}(F))
uses motion information to deliver directional or
bilateral vibrotactile feedback through 
two Haptic Winks. Additional deployment sites include the neck, upper arm,
and ankle (Fig.~\ref{fig:wink_deployment}(A), 2, 3, and 7), which could support applications such as acoustic monitoring for sleep apnea and nocturnal cough~\cite{chang2018sleepguard}, optical \gls{hr} monitoring~\cite{hettiarachchi2019validation}, and
gait analysis~\cite{rantalainen2019reliability},respectively.
The conceptual development of Wink began in September 2023,
including active literature review and the selection of sensing
modalities, form factors, and processing units.
Selected hardware prototypes developed between June 2024 and
September 2026 are shown in Fig.~\ref{fig:evolution_time}.
The current \gls{pcb} measures approximately $11\times21$\,mm,
representing a 47\% reduction in footprint compared with the
$16\times27$\,mm prototype from June 2024.
We used filament and resin 3D printing to fabricate protective,
electrically insulating housings with a $13\times23$\,mm footprint
and a thickness of 6--9\,mm. Sliding covers provide access to the
boards, and watch-style lugs accommodate interchangeable straps
(Fig.~\ref{fig:wink_deployment}(L) and~(M)).
\gls{ffc}/\gls{fpc} connectors on either side of each Wink provide
access to a shared 12-line bus (Fig.~\ref{fig:wink_block_diagram}). Nine configurable signal lines support \gls{spi}, \gls{i2c}, and
general-purpose I/O. Three dedicated lines provide regulated
3.3\,V power, battery voltage (\texttt{VB+}), and ground. The 3.3\,V supply was selected to accommodate a broad
range of components, prioritizing
hardware compatibility and high-resolution signal acquisition
over power optimization.
Addressable TCAL9538 I/O expanders (\gls{ti}) support a
theoretical maximum of 32 \gls{spi} chip-select outputs. Shared
pin assignments limit which modules can operate concurrently.
For example, the Microphone and \gls{skin_eda}--\gls{ecg} Winks
both use \gls{gpio} lines~1 and~2
(Table~\ref{tab:wink_overview}).
Fig.~\ref{fig:wink_current_battery_life} compares current
consumption and estimated runtime for individual modules and five wearable configurations.

\begin{figure}[!t]
\vspace{-2mm}
    \centering
    \includegraphics[width=\columnwidth]{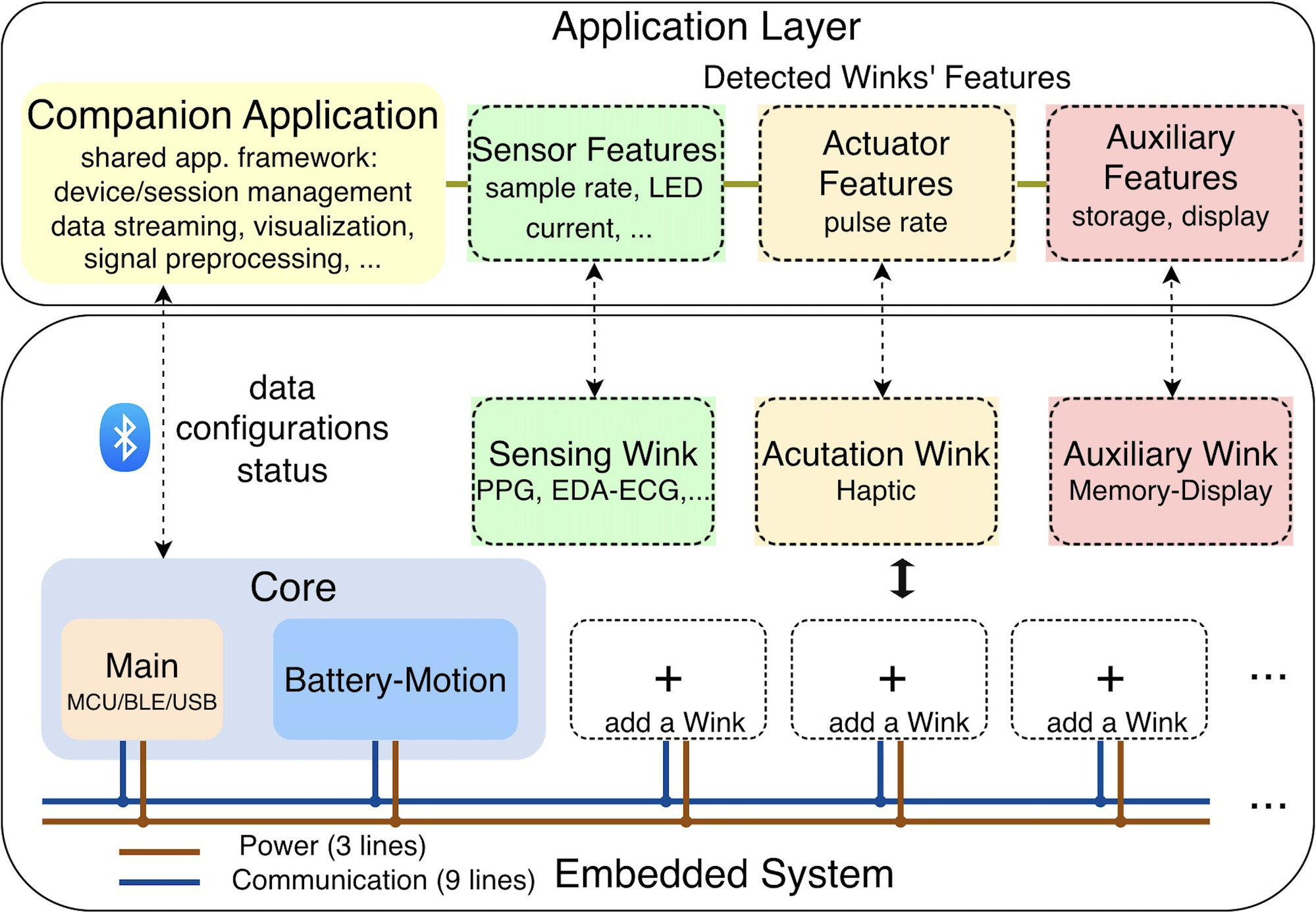}
    \vspace{-4mm}
    \caption{Plug-and-play architecture of the Wink platform, showing the reconfigurable embedded system with a reusable core and interchangeable Winks, and the corresponding application-layer features enabled upon a new Wink detection.}
    \label{fig:plug_and_play}
    \vspace{-2.5mm}
\end{figure}

\subsubsection{Main Wink}
A NORA-B126 (\mbox{u-blox, Thalwil, Switzerland}) module based on the nRF5340
(Nordic Semiconductor, Trondheim, Norway) \gls{soc} coordinates data acquisition,
processing, and \gls{ble} streaming. The BQ25186 (\gls{ti}) \gls{pmic} manages power from a
single-cell 3.7\,V Li-Po battery or a 5\,V USB-C input,
while the LDFM33PVR (STMicroelectronics, Geneva, Switzerland)
provides the regulated 3.3\,V supply. When available, USB power
supplies the system and charges the battery at 50\,mA.
The \gls{pmic} supports configuration via \gls{i2c} and a
low-power ship mode. An INA236 (\gls{ti}) power monitor measures the bus voltage and the
voltage drop across a 100\,m$\Omega$ shunt.

\subsubsection{Battery--Motion Wink}
This Wink integrates a 95\,mAh Li-Po battery and an MPU6050 (TDK InvenSense, San Jose, CA, USA)
\gls{imu} which measures acceleration and angular velocity along three axes. Additional Battery--Motion Winks can be connected in parallel
to extend the system's battery life, with series resistors
limiting equalization currents between cells. 

\subsubsection{\texorpdfstring{\gls{skin_eda}--\gls{ecg}}{EDA--ECG} Wink}
This Wink supports both \gls{skin_eda} monitoring and
\gls{ecg} acquisition using the MAX30001G \gls{afe}
(\gls{ad}) and three dry electrodes. Snap buttons soldered
directly onto the \glspl{pcb} accommodate flat and dome-shaped
Datwyler dry electrodes~\cite{datwyler_dry_electrodes}.
At the wrist, BioZ$+$ shares the \gls{ecg} \gls{vcm} electrode,
while BioZ$-$ shares the negative \gls{ecg} electrode.
Disabling BioZ during \gls{ecg} acquisition reduces
interference. The \texttt{INT2B} and \texttt{INTB} interrupt
outputs connect to \gls{gpio} lines~1 and~2, respectively.
For chest \gls{ecg}, the positive and \gls{vcm} electrodes
contact the left side of the chest, while a cable connects
the negative electrode on the right.

\subsubsection{\texorpdfstring{\gls{eeg}--\gls{ecg}}{EEG-ECG} Wink}
The ADS1291 (\gls{ti}) is a 24-bit \gls{afe} with programmable gain
and sampling rate, supporting \gls{eeg} acquisition and
higher-resolution \gls{ecg} measurements compared to the
\gls{skin_eda}--\gls{ecg} Wink.
The \gls{rld} circuit reduces common-mode interference.
For \gls{eeg}, the positive
electrode is placed at Fpz, the reference on the earlobe, and the
\gls{rld} electrode on the forehead. For wrist \gls{ecg}, the negative
and \gls{rld} electrodes contact the wrist. Both \gls{ecg} Winks
use an outward-facing positive electrode for a lead-I-like recording
when touched with a fingertip of the opposite hand.

\subsubsection{\texorpdfstring{\gls{ppg}}{PPG} Wink}
The MAX86916 (\gls{ad}) records blue, green, red, and infrared
\gls{ppg} in reflectance mode. The sampling rate and LED currents are
configurable to balance signal quality and power consumption at
each site. An MCP1640 (Microchip Technology Inc., Chandler, AZ, USA) boost converter supplies the LEDs with 5\,V
from the 3.3\,V rail.

\subsubsection{Microphone Wink}
The SPH0645LM4H-B-8 (Knowles, Itasca, IL, USA) digital \gls{mems} microphone
streams audio to the Main Wink over \gls{i2s}.

\subsubsection{Environmental Sensing Wink}
The MLX90632 (Melexis, Tessenderlo-Ham, Belgium) infrared sensor faces the skin through an
unobstructed opening for contactless temperature measurement.
The outward-facing BME680 (Bosch Sensortec, Reutlingen, Germany) measures ambient
temperature, humidity, barometric pressure, and gas resistance.
Both sensors operate at 4\,Hz by default.

\subsubsection{Haptic Wink}
A PCF8574 (\gls{ti}) I/O expander controls a vibration motor and
two status LEDs. Two push buttons connected to the expander allow
users to mark events and control the device locally.

\subsubsection{Memory--Display Wink}
The 8\,GB ZDSD64GLGEAG-R (Zetta Device, Zhangjiagang, Suzhou, China) SD-NAND memory
supports standalone recording and buffering during \gls{ble}
interruptions. A 0.78-inch monochrome \gls{pmoled} display
($80\times128$ pixels) uses an SH1107 (Sino Wealth Electronic, Shanghai, China) controller.
The memory and display share the \gls{spi} bus with separate
chip-select lines.

\subsubsection{Breakout Wink}
This Wink exposes all signal and power lines for testing
new sensors and debugging bus traffic before fabricating a
dedicated \gls{pcb}.

\begin{figure}[t]
\vspace{-2mm}
    \centering
    \includegraphics[width= 0.45\textwidth]{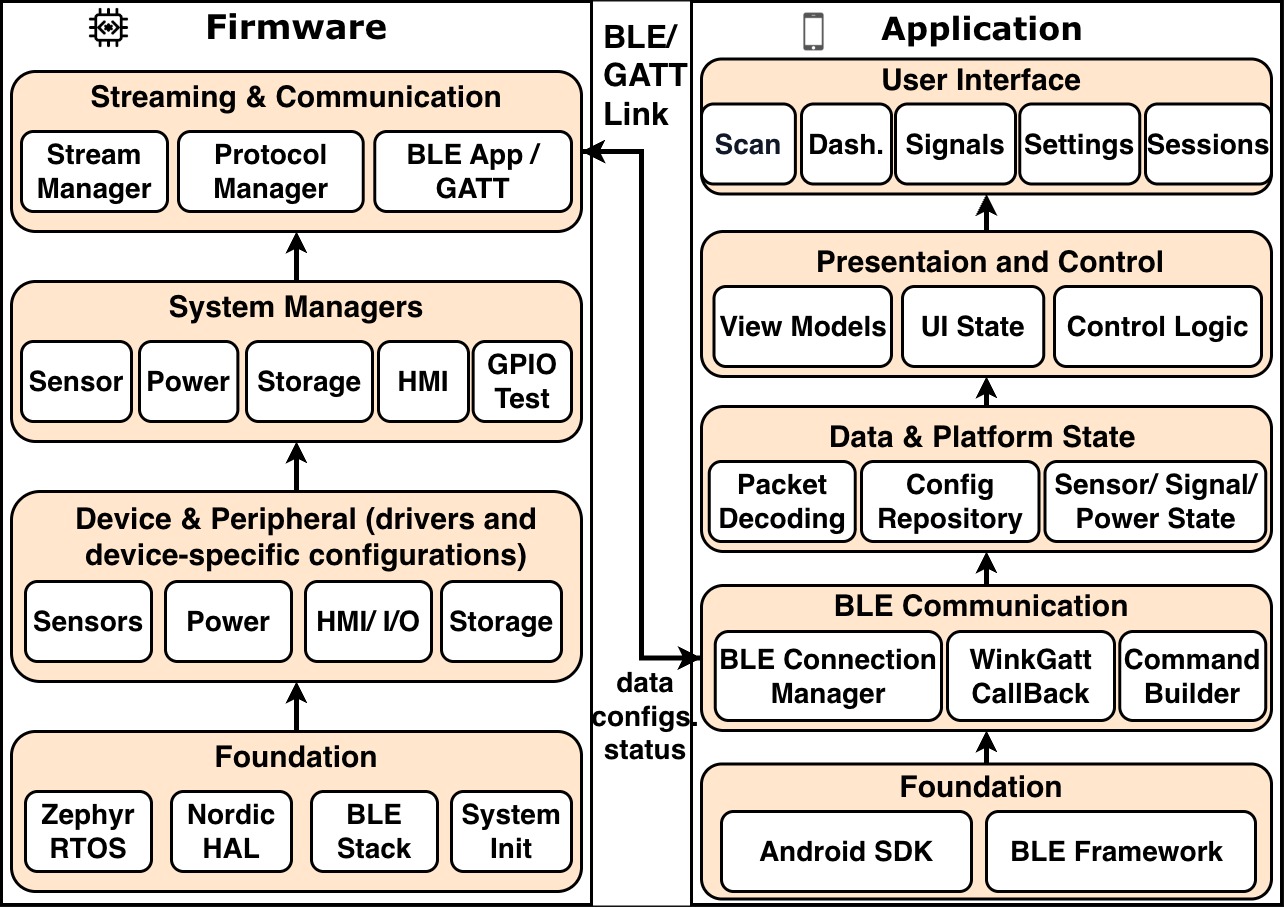}
    \caption{Firmware and Android software architecture.}
    \label{fig:software}
\vspace{-5mm}    
\end{figure}

\begin{figure*}[h]
\vspace{-2mm}
    \centering
    \includegraphics[width= \textwidth]{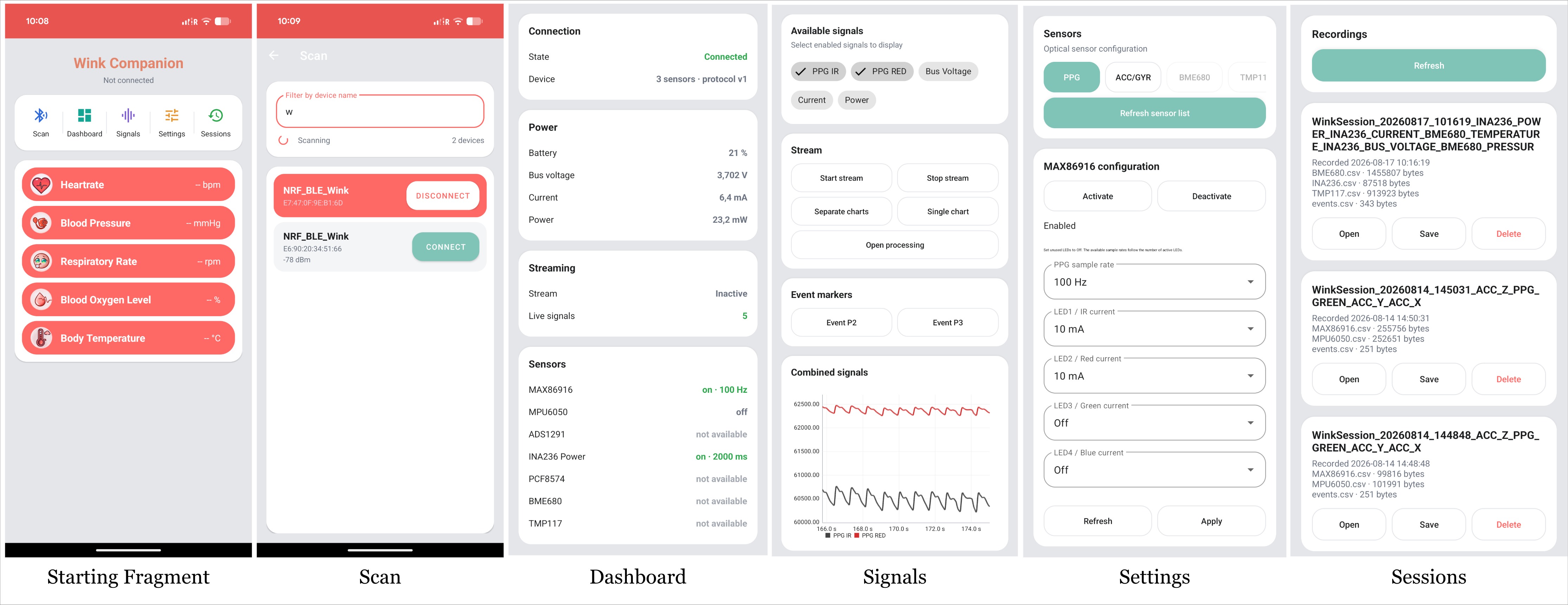}
    \caption{Main fragments of the Wink Android companion application, including the Starting, Scan, Dashboard, Signals, Settings, and Sessions interfaces for device connection, sensor configuration, live-signal monitoring, platform status, and recording management}
    \label{fig:software_application}
\vspace{-5mm}    
\end{figure*}
\vspace{-2mm}
\subsection{Software Architecture and Companion Application}
\label{sec:software}

The Wink software complements the modular hardware architecture
by adapting the available configuration, monitoring, and control
functions to the detected Winks (Fig.~\ref{fig:plug_and_play}).
It comprises embedded firmware and an Android companion
application, both organized into layers that separate
hardware-specific operations from application-level processing
and control (Fig.~\ref{fig:software}).
\subsubsection{Wink Firmware Architecture}

The Wink Firmware is organized into four principal layers, as shown on the left side of Fig.~\ref{fig:software}. The \emph{Foundation Layer}, based on the Zephyr \gls{rtos} and nRF Connect \gls{sdk}, handles system initialization, task scheduling, timing, interrupts, hardware interfaces, and \gls{ble} communication.

The \emph{Device and Peripheral Layer} provides dedicated drivers for sensing, power management, and \gls{hmi} devices, abstracting hardware-specific operations from the higher layers. The \emph{System Managers Layer} coordinates sensor activation and configuration, power management, and user interaction, separating system-level control from hardware-specific operations. The \emph{Streaming and Communication Layer} coordinates sensor streams with different sampling rates and data formats. Each transmitted frame includes a sensor identifier, session ID, packet and sample sequence numbers, the first sample's acquisition timestamp referenced to the local MCU clock, and the estimated sampling period. These fields enable timestamp reconstruction and missing-sample detection without relying solely on nominal sampling frequencies or \gls{ble} reception timestamps. For multisite recordings involving independent devices, clock offsets and drift
are compensated through synchronization markers and linear time alignment during post-processing.

\subsubsection{Common Firmware--Application Control Protocol}

A common bidirectional \gls{ble} protocol enables sensor discovery, activation, configuration, and peripheral control. 
Depending on application-specific requirements, such as signal quality, sensing modalities, and power budget, users can adjust
sampling rates, LED currents, amplifier gains, and operating
modes without recompiling or reflashing the firmware,
facilitating rapid prototyping and system-level optimization.

\subsubsection{Wink Android Application Architecture}

The Android companion application follows the five-layer architecture shown on the right side of Fig.~\ref{fig:software}. The \emph{Foundation Layer} provides Android system services, while the \emph{BLE Communication Layer} handles wireless communication. The \emph{Data and Platform State Layer} decodes received packets and maintains a consistent system state. The \emph{Presentation and Control Layer} connects this state to the \emph{User Interface Layer}. As shown in Fig.~\ref{fig:software_application}, the application comprises six fragments: Starting, Scan, Dashboard, Signals, Settings, and Sessions.
\raggedbottom
\subsubsection{Interactive Visualization and Online Preprocessing}
Acquired signals can be visualized individually or together for direct comparison across modalities. The application supports interactive low-pass, high-pass, band-pass, and band-stop \gls{fir} filtering with adjustable cutoff frequencies and filter lengths. Visualization of raw and filtered signals in the time and frequency domains facilitates immediate signal-quality assessment and filter prototyping without data export.
\subsubsection{Streaming, Recording, and Session Management}
Live streaming and recording can be enabled independently. Recorded signals and timestamped event markers are organized into acquisition sessions on the mobile device, facilitating subsequent multimodal analysis. Raw sensor data can be exported in CSV format for independent offline processing without requiring cloud services.
\subsubsection{Platform Dashboard and Runtime Monitoring}
The Dashboard presents connectivity, sensor and streaming states, battery status, current, and power consumption, enabling direct assessment of the energy requirements of different sensing configurations. Derived health parameters, such as \gls{hr}, \gls{os}, and \gls{bp}, can additionally be displayed when the corresponding processing algorithms are available.
\raggedbottom
\section{Evaluation and Results}
\label{sec:wink_evaluation}

We evaluated five Wink configurations across four studies
(Fig.~\ref{fig:wink_deployment}(B), (E)--(H)).
The first study focused on validating signal quality and
sensing reliability across participants and anatomical sites,
as well as hardware--software communication stability.
Two subsequent application-specific proof-of-concept studies
demonstrated the platform's versatility and reconfigurability.
The dual-site study enabled simultaneous operation of two
\gls{ppg} sensors for physiological investigations, while the
trunk tilt study enabled closed-loop vibrotactile feedback for
rehabilitation-oriented applications.
Finally, the extended monitoring study assessed the
feasibility of prolonged multisite monitoring during
walking, exercise, and sleep under free-living conditions.

The Ethics Committee of the Medical Faculty of Heidelberg
University approved the studies (Ref.~No.~2026-672-S).
All participants provided written informed consent before
data collection. We conducted the studies in accordance with
the Declaration of Helsinki (2024 revision).

\subsection{Multimodal and Multisite Sensing Performance}
\label{subsec:wink_seated}

This study assessed the performance of \gls{ppg}, \gls{ecg},
\gls{eeg}, \gls{st}, and \gls{acc} measurements through
\gls{hr} and \gls{rr} estimation, cardiorespiratory coupling,
\gls{ecg}--\gls{ppg} timing analysis, eye blink detection,
and \gls{st} measurements.
Twelve healthy adults (4 female, 8 male, aged 23--62 years,
$34.25\pm10.46$ years) sat quietly while wearing the headband,
chestband, and wristband (Fig.~\ref{fig:wink_deployment}(B),
(E), and~(G)). Simultaneous recordings lasted
$9.15\pm2.07$\,min. A Polar H10 (Polar Electro Oy, Kempele,
Finland) provided reference \gls{ecg}, while a biosignalsplux
system (PLUX Wireless Biosignals S.A., Lisbon, Portugal)
equipped with a respiratory belt and an optical sensor
provided reference respiration and additional \gls{ppg}
measurements, respectively.
Participants were instructed to perform three wrist \gls{ecg}
recordings by touching the outward-facing electrode with
a fingertip of the opposite hand. The detected contact
episodes lasted $59.32\pm19.80$\,s on average.

For inter-device analyses, clock offsets and linear clock
drift were estimated relative to the Polar H10.
Cardiac-event-based alignment was verified using held-out
events. Reference estimates were calculated over the
corresponding time-aligned intervals.
We assessed signal quality independently of reference
measurements using modality-specific criteria with
physiologically plausible limits and heuristically selected
thresholds.
For beat-based \gls{hr} estimation, we assessed sample
coverage, beat interval regularity, and waveform morphology
using the following criteria:
\begin{equation}
\begin{aligned}
C &\geq 0.85, \qquad
\frac{N_{\mathrm{valid}}}{N} \geq 0.80, \\
\frac{\mathrm{MAD}(I_{\mathrm{valid}})}
{\mathrm{median}(I_{\mathrm{valid}})}
&\leq 0.17, \qquad
\rho_{\mathrm{temp}} \geq
\begin{cases}
0.79 & \mathrm{ECG},\\
0.70 & \mathrm{PPG}.
\end{cases}
\end{aligned}
\label{eq:beat_quality}
\end{equation}
Here, $C$ denotes the fraction of valid samples,
$N_{\mathrm{valid}}$ the number of beat intervals within
0.30--1.72\,s (35--200\,\gls{bpm_}) out of $N$ detected intervals,
$I_{\mathrm{valid}}$ the corresponding valid intervals,
$\mathrm{MAD}$ the median absolute deviation, and
$\rho_{\mathrm{temp}}$ the waveform template correlation.

For frequency-based rate estimates, derived from the
dominant spectral frequency within the corresponding
physiological frequency band, we assessed sample coverage
and signal periodicity using
\begin{equation}
\begin{aligned}
C &\geq 0.84,\\
(S,\rho_{\mathrm{ac}}) &\geq
\begin{cases}
(0.43,0.55) & \text{ACC-derived HR},\\
(0.42,0.44) & \text{RR},
\end{cases}
\end{aligned}
\label{eq:frequency_quality}
\end{equation}
where $S$ denotes the fraction of spectral power
concentrated around the dominant frequency and
$\rho_{\mathrm{ac}}$ the autocorrelation at the
corresponding period. The inequalities apply
componentwise.

\raggedbottom

\subsubsection{Heart and Respiratory Rates}
\begin{figure}[t]
    \centering
    \includegraphics[width=.9\columnwidth]{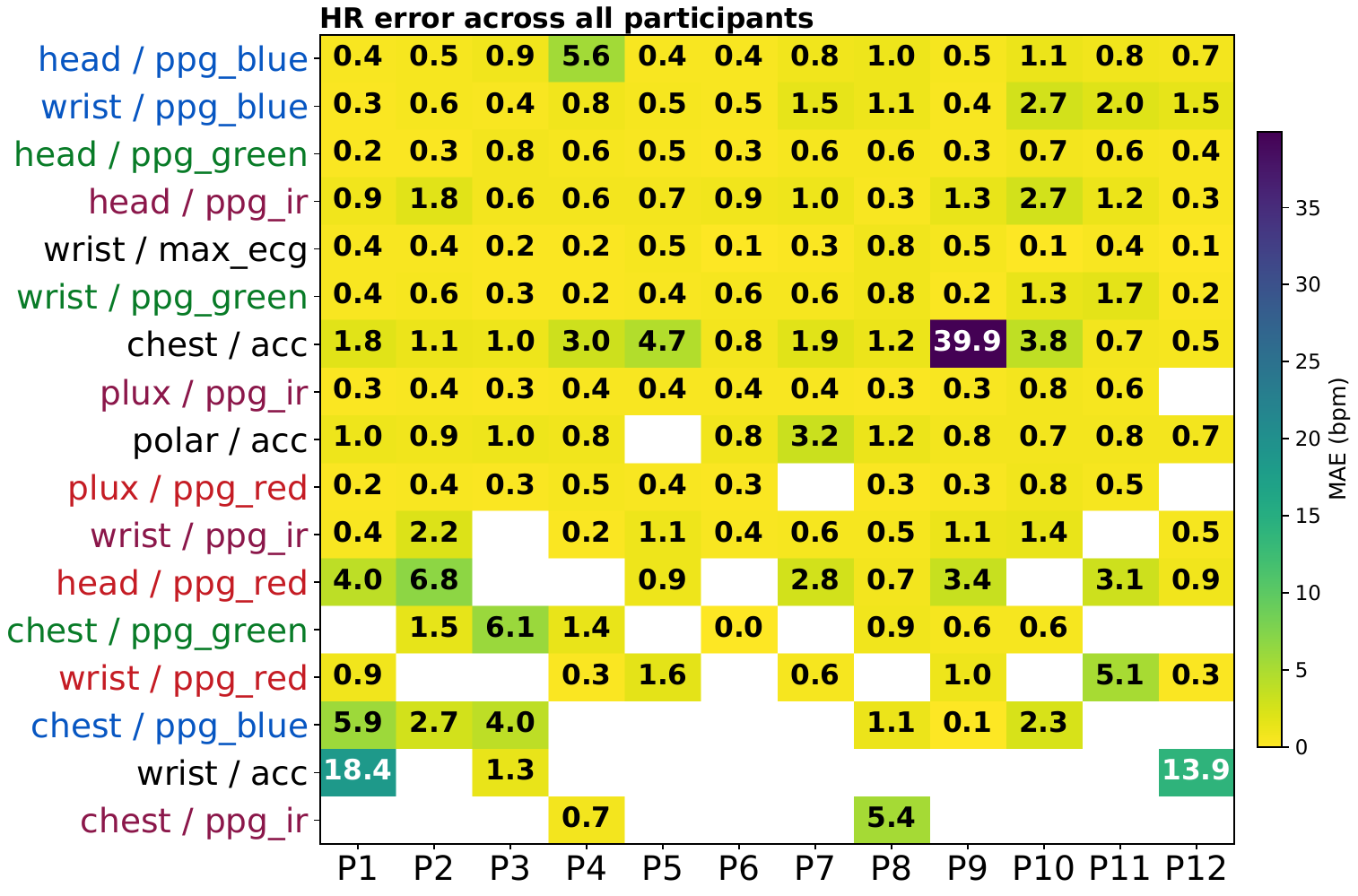}\par
    {\small (a)}\par\smallskip
    \includegraphics[width=.9\columnwidth]{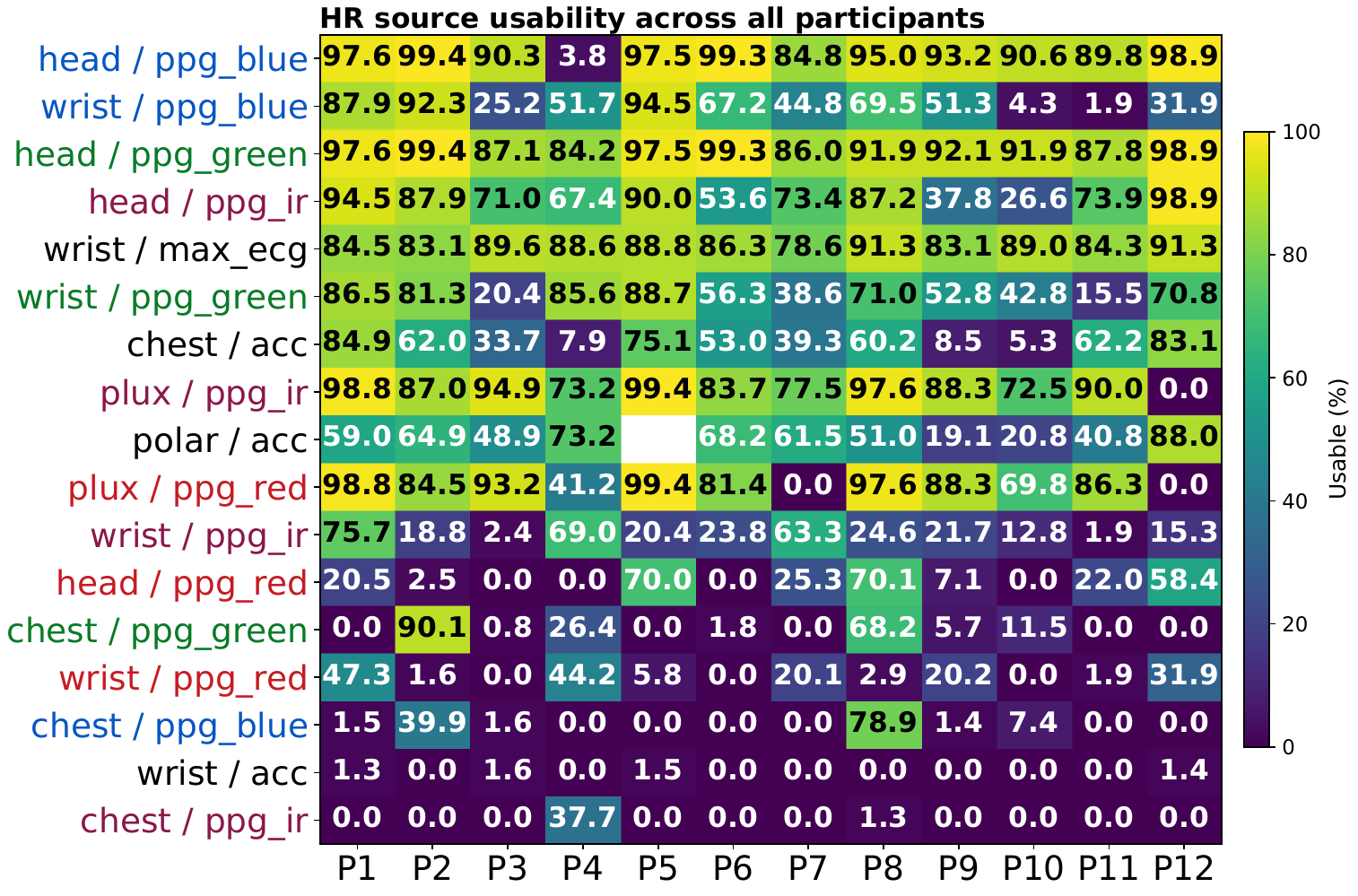}\par
    {\small (b)}
    \caption{Seated \gls{hr} by participant and signal source.
    (a) \gls{mae} in bpm against Polar H10 \gls{ecg} over matched
    10\,s windows. (b) Usable recording time (\%). For wrist
    \gls{ecg}, the denominator is assessed time within contact
    episodes. Blank cells indicate unavailable values.}
    \label{fig:hr_performance}
    \vspace{-4mm}
\end{figure}

We estimated \gls{hr} and \gls{rr} in nonoverlapping
10\,s and 30\,s windows, respectively, and calculated participant-level \glspl{mae} over matched, quality-approved
windows. Group statistics used unrounded values, explaining minor discrepancies with those derived from the figures.
Wrist \gls{ecg} yielded an \gls{hr} \gls{mae} of
$0.33\pm0.21$\,bpm (193 matched windows) and
$86.5\pm3.9\%$ usability within episodes. Green \gls{ppg}
at the head yielded $0.48\pm0.18$\,bpm (679 matched windows)
with $92.8\pm5.6\%$ usability. All 12 participants contributed
to both estimates (Fig.~\ref{fig:hr_performance}).
For \gls{rr}, chest acceleration and chest red \gls{ppg}
yielded \glspl{mae} of $1.32\pm0.59$ and
$1.88\pm2.19$\,breaths/min, respectively, across all
12 participants. Corresponding signal usability was
$60.5\pm16.0\%$ and $49.2\pm21.8\%$, respectively.

\begin{figure}[t]
    \centering
    \includegraphics[width=.9\columnwidth]{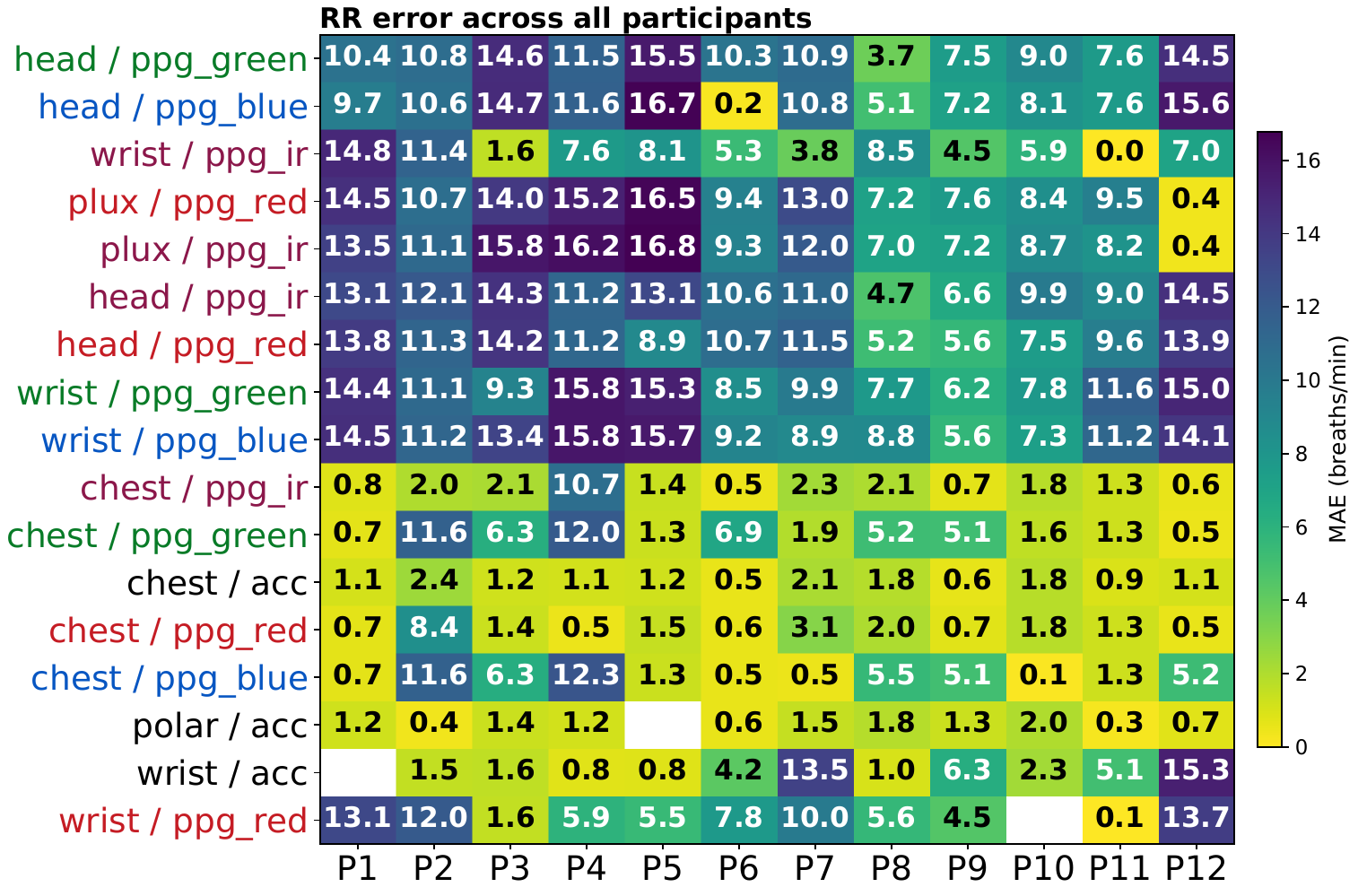}\par
    {\small (a)}\par\smallskip
    \includegraphics[width=.9\columnwidth]{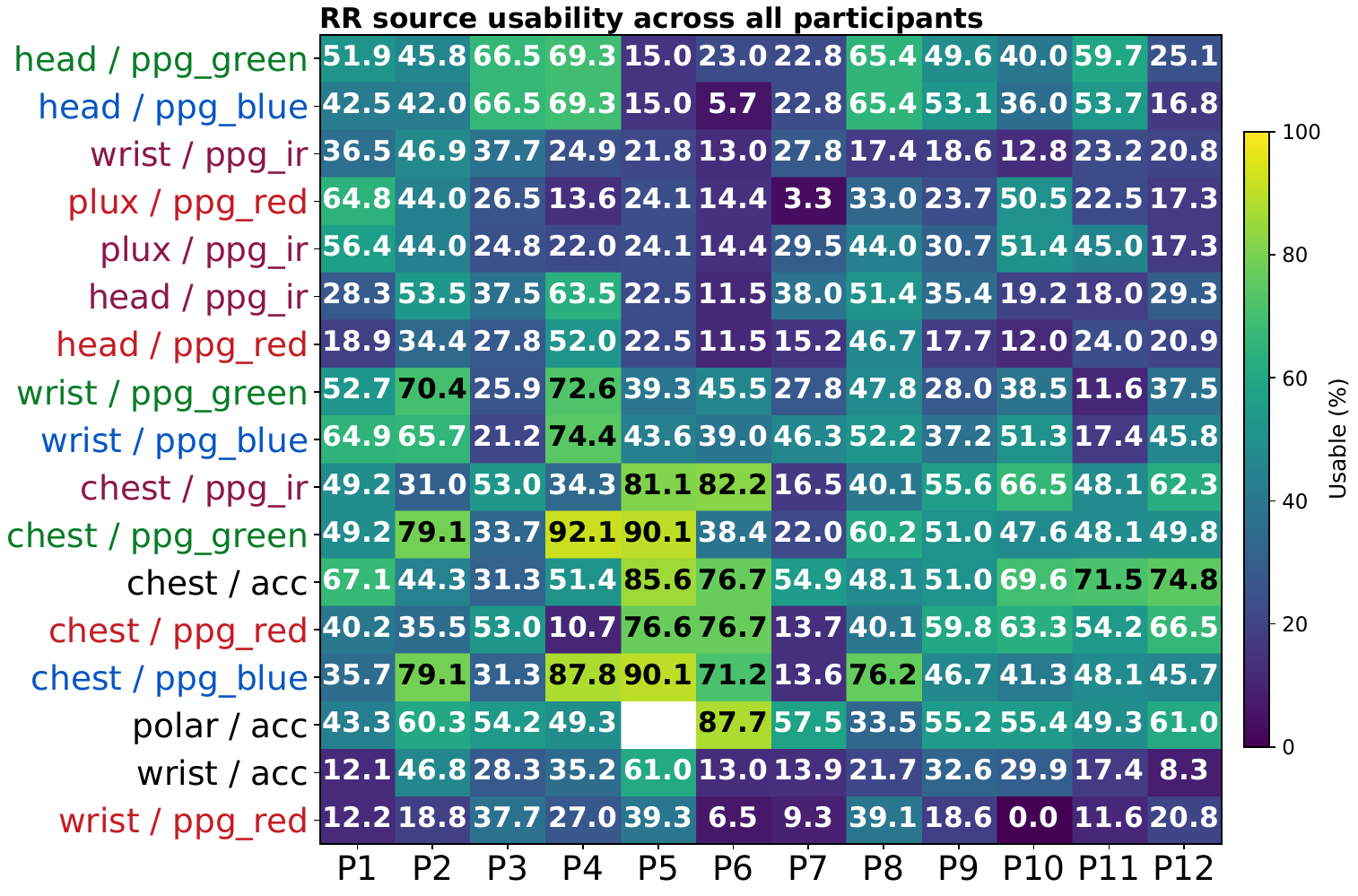}\par
    {\small (b)}
    \caption{Seated \gls{rr} by participant and signal source.
    (a) \gls{mae} in breaths/min against the respiratory belt
    over matched 30\,s windows. 
    The two PLUX optical channels share the belt clock.
    (b) Usable recording time (\%), independent of belt availability.
    Blank cells indicate unavailable values.}
    \label{fig:rr_performance}
    \vspace{-4mm}
\end{figure}

\subsubsection{Cardiorespiratory Coupling}
We quantified cardiorespiratory coupling by measuring
respiration-related \gls{hr} variations across at least
eight respiratory cycles per participant using sinusoidal
fitting. Combining chest acceleration with head and wrist
\gls{ppg} yielded peak-to-peak \gls{hr} modulations of
3.99~bpm ($p=0.00195$, $n=10$) and 3.52~bpm
($p=0.01563$, $n=7$), respectively, comparable to
3.72~bpm ($p=0.00098$, $n=11$) obtained using the
Polar H10 \gls{ecg} and PLUX respiration belt.

\subsubsection{Wrist \gls{ecg}--\gls{ppg} Timing Features}
\begin{figure}[t]
    \centering
    \includegraphics[width=\columnwidth]{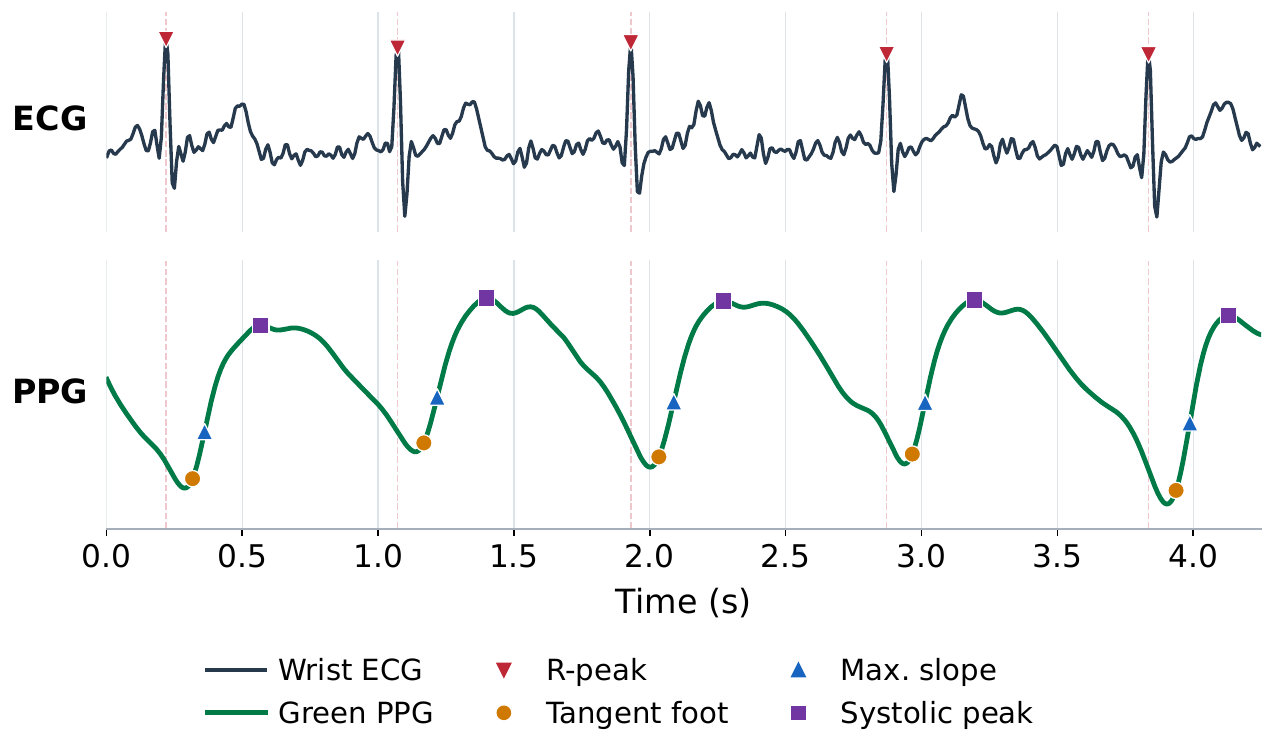}
    \caption{Wrist \gls{ecg} and green \gls{ppg} from P2.
    The R-peak starts each interval. The tangent foot, point of
    maximum slope, and systolic peak mark the three endpoints.}
    \label{fig:pat_features}
    \vspace{-3mm}
\end{figure}

We measured the intervals from each wrist \gls{ecg} R-peak to
the tangent foot, maximum upstroke slope, and systolic peak of
the corresponding green \gls{ppg} pulse
(Fig.~\ref{fig:pat_features}). Beat pairs were screened based
on waveform morphology, unique beat correspondence, and
physiologically plausible timing and ordering of the fiducial
points. Of 2,403 eligible cycles across 12 participants,
1,282 (53.3\%) were accepted, with P7 contributing no valid
pairs due to inconsistent \gls{ecg}--\gls{ppg} timing.
We calculated the median interval for each of the 31 episodes
containing valid pairs and averaged the episode medians within
each participant. Across the 11 contributing participants,
the mean intervals were $71.0\pm30.0$, $122.5\pm37.6$, and
$292.9\pm69.6$\,ms, respectively. The corresponding median
within-participant standard deviations across episodes were
4.6, 3.6, and 22.2\,ms.

\subsubsection{Eye Blink Detection}
\begin{figure}[t]
    \centering
    \includegraphics[width=.9\columnwidth]{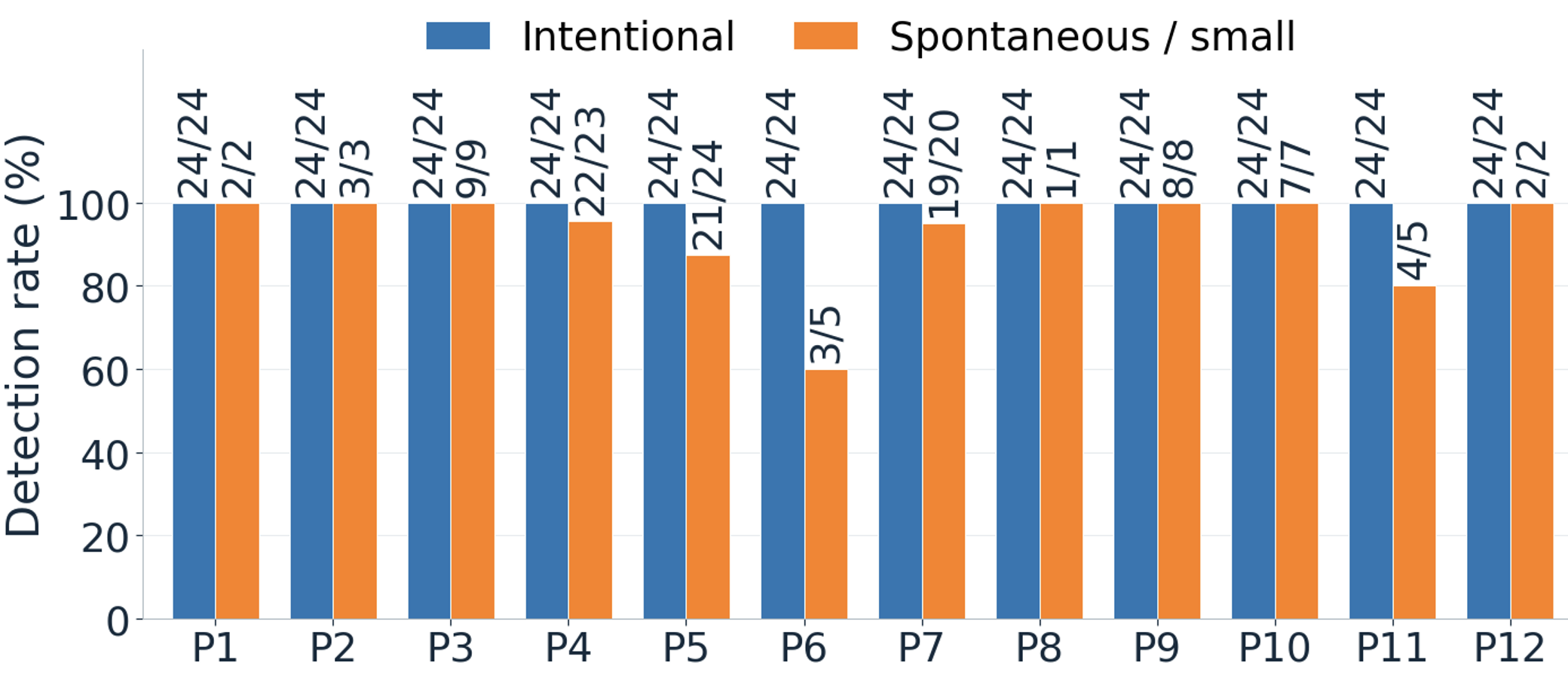}
    \caption{Blink recall for each held-out participant. Labels
    give detected events over annotated events for cued and
    spontaneous blinks.}
    \label{fig:blink_detection_accuracy}
\vspace{-4mm}
\end{figure}

A 2\,min animation cued 24 blinks per participant. We combined
detector outputs and waveform features from single-channel
forehead \gls{eeg} using logistic regression with \gls{loso}
cross-validation. We matched detections one-to-one to annotated
events within $\pm250$\,ms.
The detector identified all 288 cued blinks and 101 of 109
spontaneous blinks (92.7\%, Fig.~\ref{fig:blink_detection_accuracy}).
With 12 false positives, pooled recall was 98.0\%, precision
was 97.0\%, and the F1 score was 97.5\%. Cued and spontaneous blinks were manually annotated
through visual inspection of the forehead \gls{eeg}
waveforms.

\subsubsection{Skin Temperature}

We compared each participant's mean skin temperature recorded
by the Environmental Wink (MLX90632) with a single measurement
taken at the corresponding anatomical site using a Braun
ThermoScan~7 thermometer. Across 12 participants, the mean
absolute differences were $0.35\pm0.27\,^{\circ}\mathrm{C}$
at the head and $0.47\pm0.34\,^{\circ}\mathrm{C}$ at the
chest. Reliable reference measurements were unavailable
at the wrist.
Skin temperature was closest to ear temperature at the head,
followed by the chest and wrist, with respective mean
differences of $-0.96\pm0.52$, $-1.91\pm0.84$, and
$-4.52\pm1.78\,^{\circ}\mathrm{C}$. The wrist exhibited
the greatest inter-participant variability and was, on
average, $3.08\pm1.71\,^{\circ}\mathrm{C}$ cooler than
the mean of the head and chest temperatures.

\raggedbottom

\vspace{-2mm}
\subsection{Dual-Site Wrist PPG}
\gls{ppg} waveforms vary with measurement site~\cite{hartmann2019},
wavelength~\cite{fallow2013}, and sensor--skin contact
\cite{scardulla2020}. To demonstrate Wink's reconfigurability
and support for synchronized multisite acquisition, we
reconfigured the wristband with two identical \gls{ppg} Winks
connected to the Main and Battery--Motion core Winks
(Fig.~\ref{fig:wink_deployment}(H)). This
enabled simultaneous measurements under the same underlying
cardiovascular conditions, allowing us to investigate how
measurement site, wavelength, band tightness, and forearm
support influence \gls{ppg} signal quality.
We positioned one sensor on the dorsal wrist and the other
over the radial artery on the volar side. Each sensor
simultaneously recorded blue, green, red, and infrared
\gls{ppg} at a median effective rate of 44.9\,Hz per channel.
A Polar H10 recorded reference \gls{ecg} at 130\,Hz.

\begin{figure}[tb]
  \centering
  \includegraphics[width=0.8\columnwidth]{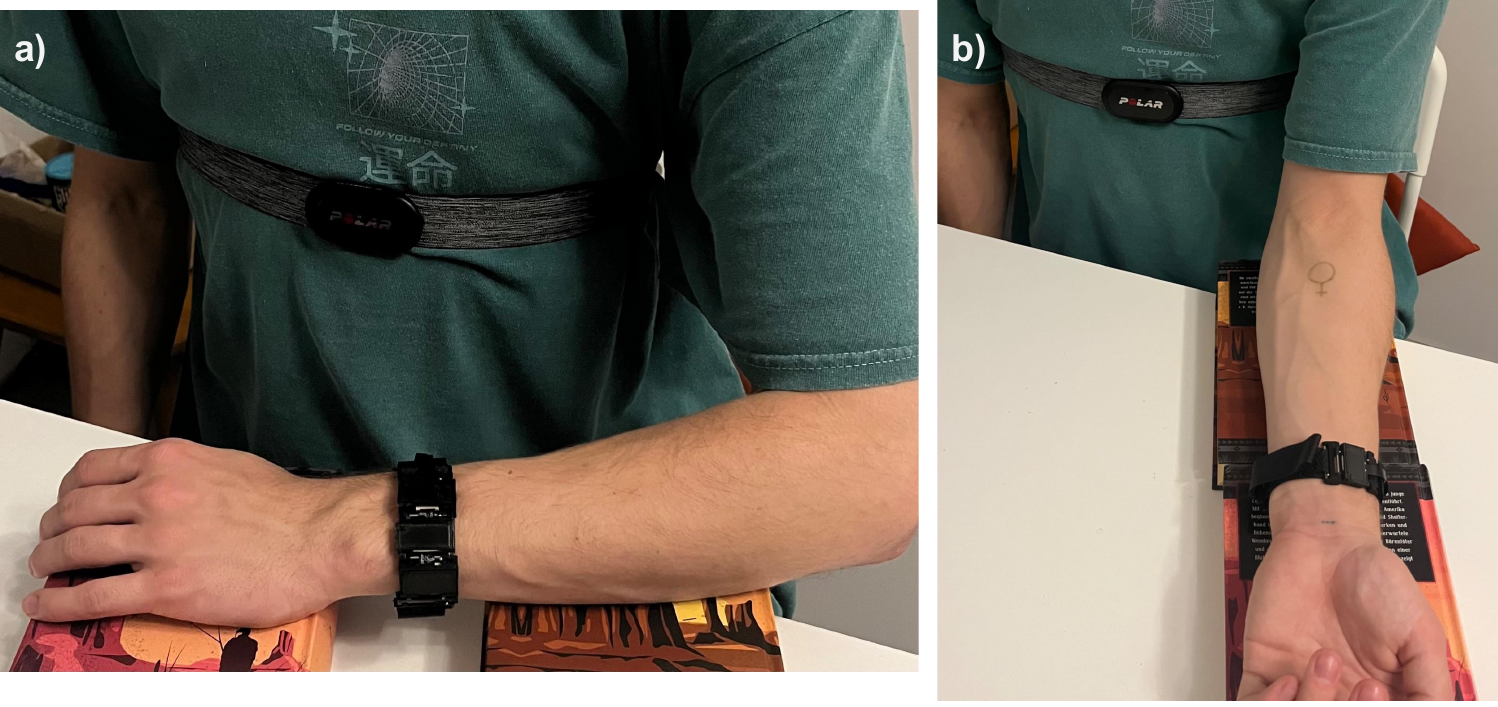}
  \caption{Forearm positioning during dual-site wrist \gls{ppg} acquisition. (a) Unloaded, palm down (RND): the wrist is suspended between two supports. (b) Loaded, palm up (LNU): the dorsal sensor bears part of the forearm's weight.}
  \label{fig:ppg-positions}
  \vspace{-4mm}
\end{figure}

Eight participants (three female, five male, aged 22--27 years)
with no reported cardiovascular disease rested their left
forearm on two supports (Fig.~\ref{fig:ppg-positions}).
In unloaded trials, the wrist was suspended between the
supports, preventing external pressure on either sensor.
In loaded trials, the downward-facing sensor rested on a
support and bore part of the forearm's weight, increasing
local sensor--skin contact pressure.
At normal band tightness, we tested both unloaded (RND, RNU)
and loaded (LND, LNU) conditions with the palm facing down
and up, respectively. We repeated the unloaded trials with
a tighter band (RTD, RTU). The normal band circumference
exceeded wrist circumference by 1.2\,cm and was reduced
by approximately 0.6\,cm for the tighter fit.
Trial order was randomized within each band setting.
Each trial lasted 140\,s, of which the central 120\,s
were analyzed.

\begin{figure*}[ht]
  \centering
\includegraphics[width=\textwidth]{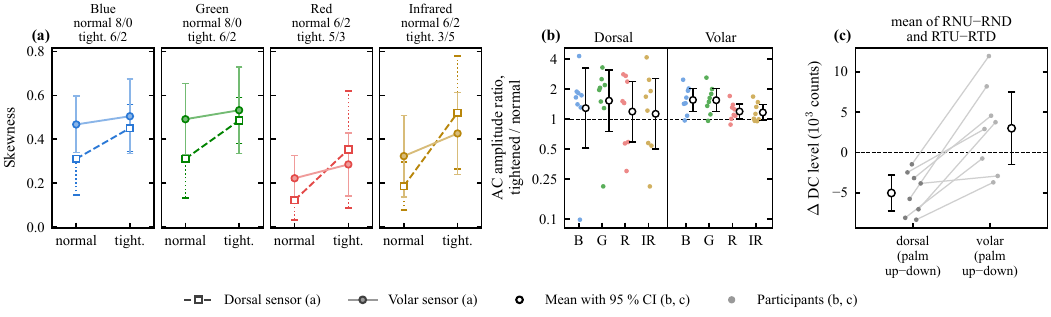}
  \caption{Dorsal and volar wrist \gls{ppg} without arm load
  ($n=8$). (a) Mean pulse skewness. Counts show participants
  with higher/lower volar skewness relative to the dorsal site.
  (b) Geometric mean tightened-to-normal \gls{ac} amplitude
  ratios for blue (B), green (G), red (R), and infrared (IR) on
  a logarithmic axis. Panels (a) and (b) average over
  orientations within participants. (c) Change in reconstructed
  \gls{dc} (palm up minus palm down), averaged across wavelengths
  and band settings within participants. Gray lines pair sites.
  Error bars show 95\% confidence intervals.}
  \label{fig:ppg-results}
  \vspace{-5mm}
\end{figure*}

We assessed beat timing accuracy, pulse morphology, and
sensitivity to sensor--skin contact across sites and
wavelengths. After offline alignment, we paired each
\gls{ecg} R-peak with at most one pulse onset per channel
within $\pm250$\,ms of the channel-specific median delay.
Interval error was defined as the mean absolute difference
between consecutive matched pulse intervals and corresponding
R--R intervals~\cite{rehman2024}.
Lower interval error indicated greater beat timing accuracy,
while relative spectral power and pulse skewness
characterized cardiac periodicity and pulse morphology,
respectively~\cite{elgendi2016}. We additionally examined
\gls{ac} amplitude and within-channel \gls{dc} changes
to characterize the influence of sensor--skin contact. To avoid confounding anatomical site with external loading,
we compared sites only under unloaded conditions.
We analyzed amplitude ratios on the logarithmic scale
and applied exact two-sided sign-flip tests to paired
contrasts, with Holm correction for multiple comparisons
within each metric, comparison, and aggregation
level~\cite{Holm1979}. We descriptively classified changes
as consistent when at least seven of eight participants
exhibited the same direction, allowing for one individual
exception.

Blue and green yielded lower mean interval errors than red
and infrared at both sites across all six conditions.
Under normal band tightness without external loading,
all eight participants exhibited higher volar than dorsal
relative spectral power and pulse skewness for blue and
green after averaging across orientations. Tightening
reduced the mean skewness differences between sites
(Fig.~\ref{fig:ppg-results}(a)). Tightening increased volar \gls{ac} amplitude, with
geometric mean tightened-to-normal ratios of 1.56, 1.55,
1.19, and 1.17 for blue, green, red, and infrared,
respectively (Fig.~\ref{fig:ppg-results}(b)).
With the palm up, tightening consistently reduced volar
interval error across all wavelengths, with the largest
mean reduction observed for red (29.9\,ms).
After averaging across wavelengths, tightening increased
\gls{dc} levels at both sites in both orientations
(all four Holm-adjusted $p<0.05$). Dorsal \gls{dc} was lower with the palm up in six
participants at each band setting and in all eight after
averaging across settings (Fig.~\ref{fig:ppg-results}(c)).
With the palm up, loading the dorsal sensor increased
blue and green skewness in all eight participants and
reduced green interval error in seven.
Overall, blue and green provided the most accurate beat
timing across both wrist sites, while the volar site
exhibited higher relative spectral power and skewness
for these wavelengths under normal, unloaded conditions.
Tightening reduced the morphological differences between
sites, highlighting the influence of sensor--skin contact
on site comparisons. By supporting synchronized acquisition
from two identical sensing modules within a single wearable,
Wink enabled systematic, within-participant comparisons
across anatomical sites and wavelengths while minimizing
the influence of temporal cardiovascular variability.
Contact pressure was not measured, and the fixed block
order limits attribution of the observed changes to
tightness alone.

\subsection{Trunk Tilt Feedback With the Wink Waistband}
\label{subsec:posture_control}
Wearable vibrotactile systems can signal deviations from
upright posture~\cite{sienko2018sensoryaugmentation,
Lee2012BalanceTrainer,Anctil2022VibrotactileFeedback}.
To investigate Wink's adaptability beyond physiological
monitoring, we repurposed the Main and Battery--Motion
core Winks and added two Haptic Winks to implement a
closed-loop posture feedback system.
Using the same hardware with two software-defined feedback
strategies, we investigated whether directional cues could
reduce lateral trunk sway during tandem stance and bilateral
warnings could limit forward trunk tilt during box handling.

\begin{figure}[t]
\vspace{-2mm}
    \centering
    \includegraphics[width= 0.35\textwidth]{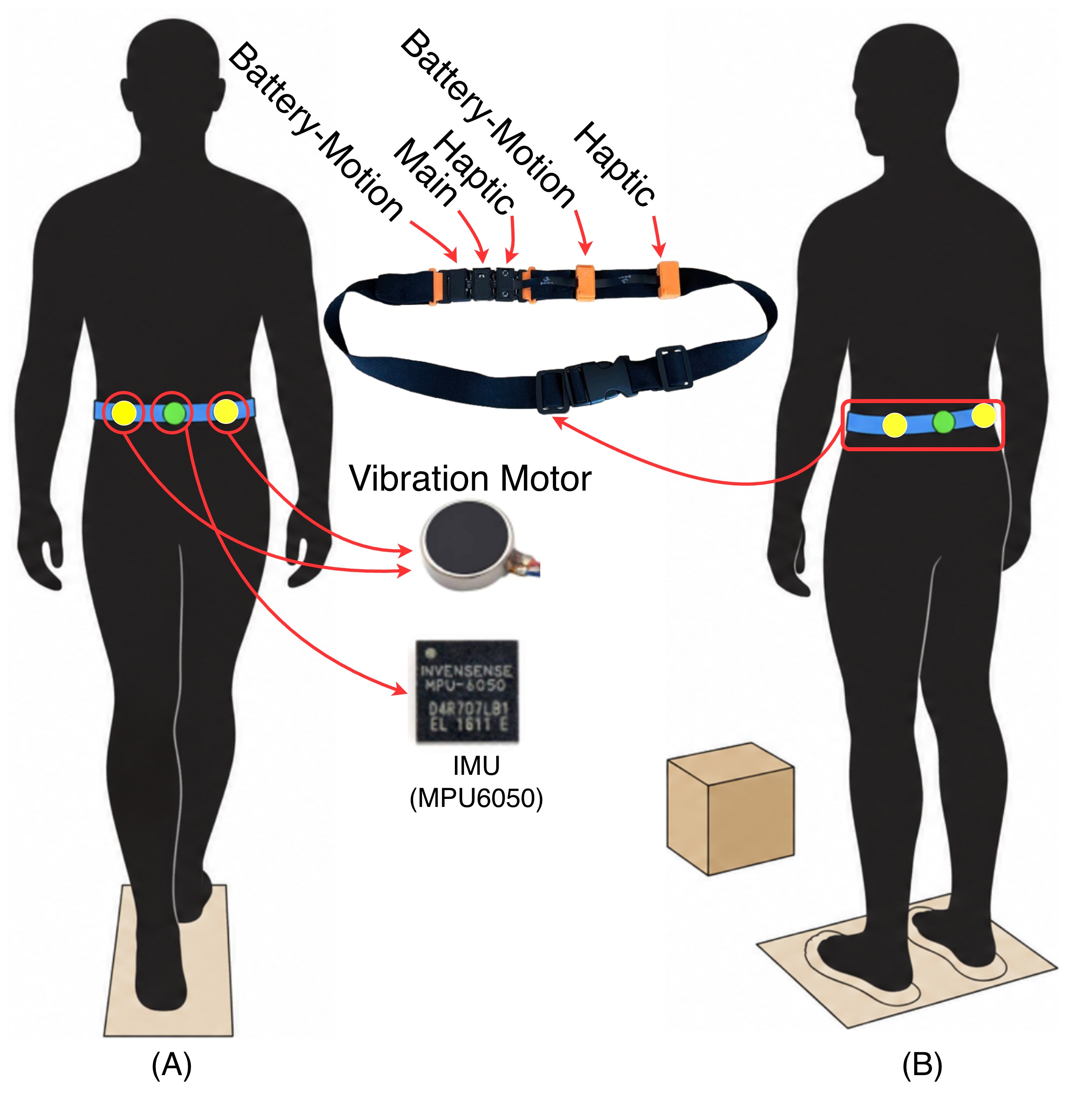}
\caption{Postural feedback setups showing \gls{imu} and motor placement on the Wink waistband. (A) Eyes-closed tandem stance (\gls{ml_}). (B) Starting stance for repeated box pick-up and placement (\gls{ap}).}
    \label{fig:postural_control}
\vspace{-6mm}    
\end{figure}

The waistband (Fig.~\ref{fig:wink_deployment}(F) and Fig.\,\ref{fig:postural_control})
positioned the \gls{imu} over the lumbar spine and one
Haptic Wink on each side of the waist. The Main Wink
streamed acceleration and angular velocity at 40\,Hz
via \gls{ble} to the Android application, where a
complementary filter estimated \gls{ml_} and \gls{ap}
trunk tilt relative to each participant's upright posture,
calibrated separately for each task. The application
independently controlled both motors in real time while
recording trunk tilt and motor states.

For \gls{ml_} feedback, we defined a dead zone of
$\pm 1$~\gls{sd} of lateral tilt measured during 10\,s
of quiet standing. The motor on the side of the lean
cued participants to move away from the vibration.
For \gls{ap} feedback, both motors signaled forward
tilt beyond a preset $32^{\circ}$ threshold.
In both modes, vibration began $0.15^{\circ}$ beyond
the threshold, increasing from 1 to 3 and 5 pulses/s
with progressively larger deviations.

Twelve healthy adults (4 female, 8 male) performed both
tasks with and without feedback. We evaluated task-specific
primary outcomes using two-sided paired $t$-tests
(without minus with feedback) and summarized secondary
outcomes descriptively.

\emph{Tandem stance.}
Participants performed two randomized 30\,s eyes-closed
tandem stance trials per condition
(Fig.~\ref{fig:postural_control}(A)). Two trials were
repeated due to eye opening or chair support.
The primary outcome, \gls{ml_} \gls{rms} deviation,
averaged over both valid trials per participant and
condition, decreased from $0.97^{\circ}$ without feedback
to $0.63^{\circ}$ with feedback in the group, with
reductions in 11 of 12 participants (mean paired
reduction $0.34^{\circ}$, 95\% CI
$0.17^{\circ}$--$0.51^{\circ}$, $t(11)=4.31$, $p=0.001$).
Among secondary outcomes, time within the dead zone
increased from 19.61\% to 43.08\%, while two-dimensional
sway, quantified by the 95\% ellipse area of the
\gls{ap}--\gls{ml_} tilt trajectory, showed no
consistent reduction.

\emph{Box handling.}
Participants lifted and lowered a box to a metronome
(Fig.~\ref{fig:postural_control}(B)) in two 30\,s trials,
first without and then with feedback. A \gls{ble}
disconnection, subsequently resolved by increasing
transmit power, left 11 complete pairs.
The primary outcome, mean peak forward tilt across
five repetitions per trial, decreased in all 11
participants, from a group mean of $55.47^{\circ}$
to $40.41^{\circ}$ (mean paired reduction
$15.05^{\circ}$, 95\% CI $5.44^{\circ}$--$24.66^{\circ}$,
$t(10)=3.49$, $p=0.006$). Secondary outcomes,
time above $32^{\circ}$ and \gls{ap} \gls{rms}
deviation, decreased by 7.73 percentage points and
$10.21^{\circ}$, respectively. Fixed trial order
precluded isolating feedback effects from practice
or other order effects.

Overall, the waistband demonstrated Wink's ability
to integrate continuous motion sensing and distributed
vibrotactile actuation within a closed feedback loop.
Directional feedback reduced lateral trunk sway during
tandem stance, while bilateral feedback was associated
with lower forward tilt during box handling. Both
strategies were implemented through software changes
alone, illustrating how the same wearable hardware
can accommodate distinct rehabilitation-oriented tasks.

\vspace{-2mm}
\subsection{Extended Monitoring in Free-Living Conditions}
\label{subsec:wink_extended}

We investigated Wink's suitability for prolonged
multimodal monitoring under free-living conditions,
assessing wearing comfort, operational stability,
\gls{ble} connectivity, and variations in signal
usability and estimation accuracy across anatomical
sites, participants, and recording sessions.
We further explored how simultaneous cardiovascular
and motion measurements could help interpret overnight
\gls{hr} changes in relation to body movements and
sleep-stage transitions.

\begin{figure*}[t]
    \centering
    \includegraphics[width=\textwidth]{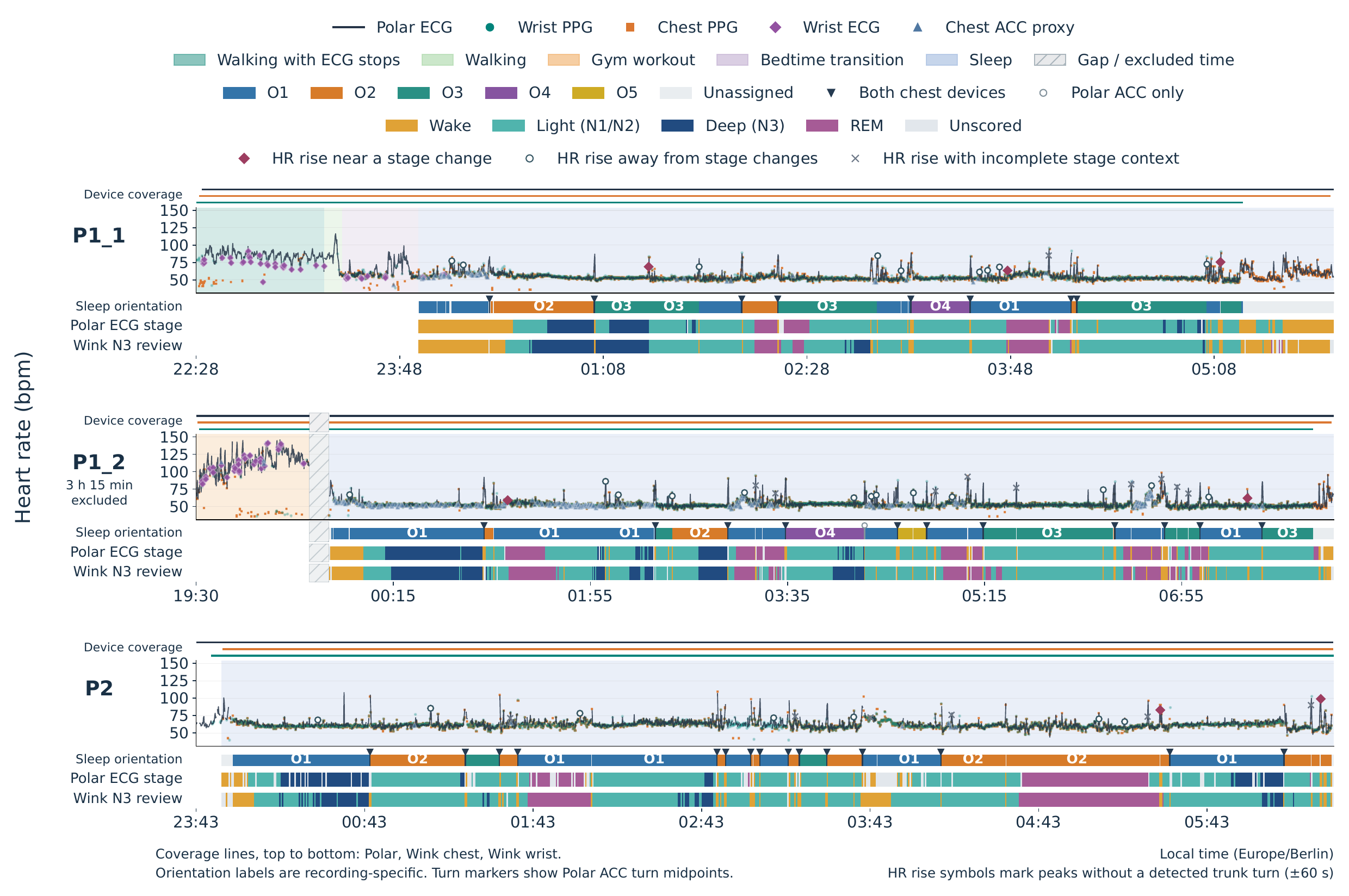}
    \caption{Recording coverage and \gls{hr} estimates during
    walking, exercise, and sleep across three free-living
    sessions. Overnight tracks illustrate trunk orientation,
    matched turns (triangles), sleep stages estimated from
    Polar H10 \gls{ecg} and Wink signals, and \gls{hr} rises
    without a detected trunk turn within 60\,s.}
\label{fig:01_recording_timeline_hr_and_turn_free_rises}
\vspace{-4mm}
\end{figure*}

Two healthy participants (one female, one male) wore the Wink
chestband and wristband (Fig.\,\ref{fig:wink_deployment} (E) and (G) and Fig.\,\ref{fig:wink_current_battery_life}.B) alongside a Polar H10.
A cross-shaped adhesive patch secured the chest module.
P1 walked before sleep in P1\_1 and exercised at a gym
before sleep in P1\_2, additionally recording wrist
\gls{ecg} during walking breaks and after exercise sets.
P2 wore the devices overnight only.
Concurrent recording durations were 6.82, 9.25, and
6.59\,h for P1\_1, P1\_2, and P2, respectively
(Fig.~\ref{fig:01_recording_timeline_hr_and_turn_free_rises}).
In P1\_2, we excluded approximately 3\,h 15\,min of
intentional non-wear while P1 showered and traveled
home before reapplying the devices.
Both participants reported sleeping comfortably while
wearing the devices. All Wink devices remained operational
throughout the recording periods, with no observed
\gls{ble} disconnections.

\subsubsection{Rate Agreement and Signal Usability}
\begin{figure}[ht]
\vspace{-3mm}
    \centering
    \includegraphics[width=\columnwidth]{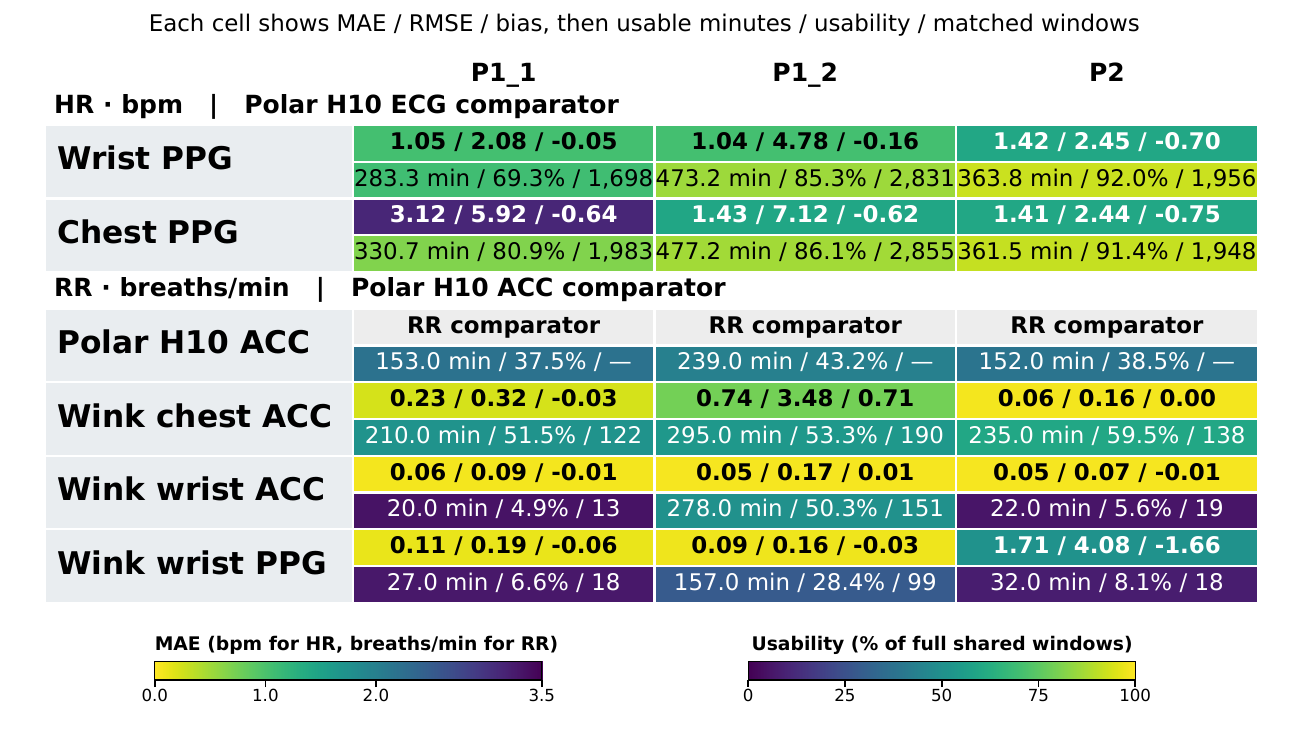}
    \caption{Rate agreement and usability over each retained
    session. Polar H10 \gls{ecg} and acceleration provided the
    respective \gls{hr} and \gls{rr} comparators. Errors and bias
    use matched windows. Usable minutes and usability refer to
    each source separately.}
    \label{fig:sleep_table_performances}
    \vspace{-6mm}
\end{figure}

Following the first study \ref{subsec:wink_seated}, we assessed \gls{hr} and
\gls{rr} agreement and signal usability, using 10\,s
and 60\,s windows, respectively. Here, we calculated
usability as the percentage of complete windows within
the concurrent three-device recording period that
passed source-specific quality checks. We combined
concordant optical channels at each site and calculated
\gls{mae} over mutually accepted windows. Across P1\_1, P1\_2, and P2, respectively, wrist
\gls{ppg} yielded \gls{hr} \glspl{mae} of 1.05, 1.04,
and 1.42\,bpm against Polar H10 \gls{ecg}, with
69.3\%, 85.3\%, and 92.0\% usability. In P2, chest
\gls{ppg} achieved comparable performance
(1.41\,bpm, 91.4\% usability).
Against Polar H10 acceleration, Wink chest acceleration
yielded \gls{rr} \glspl{mae} of 0.23, 0.74, and
0.06\,breaths/min across 122, 190, and 138 matched
windows, respectively. Although wrist acceleration
yielded smaller errors (0.05--0.06\,breaths/min),
only 13, 151, and 19 windows were matched.
Chest acceleration provided higher and more consistent
\gls{rr} usability (51.5--59.5\%) than wrist acceleration
(4.9--50.3\%), highlighting the importance of considering
both accuracy and usability when selecting sensing sites
(Fig.~\ref{fig:sleep_table_performances}).

\subsubsection{Overnight Trunk Turns}

To assess Wink's ability to track overnight postural
changes, we independently detected trunk turns from
Wink and Polar H10 chest acceleration. A turn required
an orientation change of at least $35^{\circ}$ between
two positions maintained for at least 30\,s each.
We paired turn intervals one-to-one when they overlapped
or were at most 30\,s apart. Both devices detected
35 turns, of which 34 (97.1\%) matched.

\subsubsection{Exploratory Sleep Staging}

We investigated whether multisite Wink measurements
could provide sleep-stage estimates comparable to
those derived from chest \gls{ecg}. We applied the
pretrained \textit{wav2sleep} model~\cite{pmlr-v259-carter25a}
to 30\,s epochs to estimate wake, light sleep (N1/N2),
deep sleep (N3), and \gls{rem} sleep. For Polar H10, we used \gls{ecg} alone. For Wink,
we fused independently estimated stage scores from
wrist and chest green \gls{ppg} and a respiratory
waveform derived from chest acceleration. We additionally
used wrist \gls{ppg} scores to reclassify selected
light-sleep epochs as N3. For each held-out participant,
we selected the fusion and N3 rules using the other
participant's \gls{ecg}-derived labels, keeping both
P1 sessions in the same fold.
Both approaches scored 2,362 of 2,530 overnight epochs
and agreed on 2,045 (86.6\%). Agreement was 84.4\%,
87.4\%, and 87.6\% in P1\_1, P1\_2, and P2,
respectively. In the absence of polysomnography,
these results quantify agreement between model
estimates rather than sleep-staging accuracy.

\subsubsection{Overnight Heart Rate Rises}

To investigate the relationship between cardiovascular
activity, body movement, and sleep, we identified
sustained overnight \gls{hr} rises of at least 8\,bpm
above the local baseline and examined their temporal
proximity to trunk turns and estimated sleep-stage
transitions.

Of 80 detected rises, 79 had sufficient accelerometer
data for analysis. Of these, 27 (34.2\%) occurred
within 60\,s of a trunk turn. Among the remaining
52 rises, 36 had usable sleep-stage estimates, of
which seven (19.4\%) occurred within 60\,s of an
estimated stage transition
(Fig.~\ref{fig:01_recording_timeline_hr_and_turn_free_rises}).

Overall, Wink supported concurrent wrist and chest
monitoring for up to 9.25\,h under free-living
conditions. Wrist \gls{ppg} provided low \gls{hr}
estimation errors, while chest acceleration offered
more consistent respiratory signal usability.
The complementary sensing modalities further enabled
the joint investigation of cardiovascular, postural,
and sleep-related changes throughout extended
recordings. The limited number of participants and
sessions restricts generalization of these findings.

\section{Discussion}

\subsection{Reconfigurability and Multimodal Monitoring}

Health monitoring outside clinical settings requires
adaptability to different sensing requirements, anatomical
sites, activities, and monitoring durations. Wink addresses
these needs through plug-and-play hardware and software,
runtime configurability, and simultaneous multimodal
acquisition.
Standardized electrical and mechanical interfaces enable
the addition, removal, and repositioning of sensing and
actuation modules. The wristband, chestband, and headband
share four Winks despite their different sensing
requirements (Fig.~\ref{fig:wink_current_battery_life}(B)).
Additional Battery--Motion Winks can extend operating
time, while automatic module detection and runtime
configuration enable acquisition parameters to be adjusted
without reflashing the firmware.
Wink also supports cross-modal analyses and controlled
multisite comparisons. Building on previous multisite
\gls{ppg} studies~\cite{karolcik2023multisite}, we used
identical sensors to investigate the influence of anatomical
site, wavelength, band fit, forearm orientation, and
external loading on signal quality~\cite{shimazaki2018pressure}.
\subsection{From Monitoring to Closed-Loop Applications}

An important aspect of Wink's architecture is the reuse
of individual modules across different applications.
For example, the same Battery--Motion Wink supported
respiratory monitoring, overnight posture tracking,
and real-time trunk tilt estimation. Adding two Haptic
Winks extended the platform from passive monitoring
to closed-loop feedback, while software-defined control
enabled two distinct feedback strategies without further
hardware modifications. 

Extended monitoring further demonstrated the feasibility
of integrating complementary measurements into daily
activities and sleep. Concurrent wrist and chest
recordings enabled cardiovascular changes to be examined
alongside trunk movements and estimated sleep stages,
illustrating how multimodal sensing can provide context
for otherwise isolated observations. Differences in
signal usability across sites also motivate adaptive
sensor selection and quality-based fusion
\cite{meier2024robust} during prolonged monitoring. The Memory--Display Wink can also display key parameters, such as \gls{hr} \& \gls{os} and power status and back up data locally.

\subsection{Openness, Sustainability, and Limitations}

Wink's open-source architecture, raw data access, and configurable acquisition settings support reproducible
research and independent algorithm development. Hardware modularity and the Breakout Wink simplify debugging, accelerate prototyping, and facilitate the
integration of new sensors.

Hardware reuse also offers potential sustainability benefits. Individual Winks can be replaced, upgraded, or repurposed independently, potentially extending the service life of existing electronics and reducing the
need for application-specific \glspl{pcb}. 
Several limitations remain. Shared bus resources constrain the simultaneous operation of certain module combinations, while additional sensing modalities introduce trade-offs between functionality, power consumption, and wearing
comfort. Independent device clocks also require temporal alignment for cross-device analyses. Although both participants reported comfortable overnight wear and no \gls{ble} disconnections were observed during extended
monitoring, larger and longer studies are needed to establish long-term reliability and user acceptance. Furthermore, the exploratory sleep-stage estimates require validation against polysomnography.

\section{Conclusion}
We presented Wink, an open-source modular wearable
platform that combines a small form factor with
plug-and-play hardware and software and runtime
reconfigurability. Across four
studies, five wearable configurations demonstrated
the feasibility of simultaneous multimodal and multisite
monitoring, extended wear, and closed-loop feedback
without redesigning the core electronics.
By allowing sensing, processing, power, and actuation
modules to be independently adapted and reused, Wink
facilitates the transition between experimental setups
and healthcare applications. Its open-source architecture
supports research continuity, independent verification,
and security auditing, while local data acquisition
and processing give users greater control over their
data and reduce dependence on proprietary infrastructure.
Future work will investigate lower-voltage architectures
to extend battery life while preserving signal quality
and resolution, alongside electrode miniaturization
to improve wearing comfort. We will further evaluate
acoustic and \gls{skin_eda} sensing under free-living
conditions and integrate edge-AI coprocessors for
energy-efficient on-device processing and inference.
Beyond these developments, Wink's open architecture
invites contributions from other research groups.
Such collaborative efforts could foster an ecosystem
of reusable sensing and actuation modules, algorithms,
and applications, supporting the continued development
of wearable healthcare systems.
\section*{Acknowledgment}
This work was partially supported by the Hector Stiftung.
The authors would also like to thank Datwyler \cite{datwyler_dry_electrodes} for providing
dry electrodes and supporting the development of the platform.

\bibliographystyle{setups/unsrt2authabbrvpp}    
\bibliography{references}

@inproceedings{nvp,
  author={Su, Fang and Ma, Kaisheng and Li, Xueqing and Wu, Tongda and Liu, Yongpan and Narayanan, Vijaykrishnan},
  booktitle = {Des. Autom. Test Eur. ({DATE}), Lausanne Switzerland},
  doi={10.23919/DATE.2017.7927131},
  number={},
  pages={966-971},
  title={{Nonvolatile} {Processors}: {Why} is it {Trending}?},
  volume={},
  month={Mar.},
  year={2017}
}

@article{tegegne2026wearable,
  title={Wearable Devices for Remote Monitoring of
         Chronic Diseases: Systematic Review},
  author={Tegegne, Masresha Derese and
          Kalhori, Sharareh Rostam Niakan and
          Haas, Paulo and Sobotta, Viktor MG and
          Warnecke, Joana and Deserno, Thomas M},
  journal={JMIR mHealth and uHealth},
  volume={14},
  pages={e74071},
  year={2026},
  doi={10.2196/74071}
}

@article{haghi2021wearable,
  title={Wearable devices in health monitoring from the environmental towards multiple domains: A survey},
  author={Haghi, Mostafa and Danyali, Saeed and Ayasseh, Sina and Wang, Ju and Aazami, Rahmat and Deserno, Thomas M},
  journal={Sensors},
  volume={21},
  number={6},
  pages={2130},
  year={2021},
  publisher={MDPI}
}

@article{najafi2024versasens,
  title={VersaSens: An Extendable Multimodal Platform for Next-Generation Edge-AI Wearables},
  author={Najafi, Taraneh Aminosharieh and Calero, Jos{\'e} Angel Miranda and Thevenot, J{\'e}r{\^o}me and Duc, Benjamin and Albini, Stefano and Amirshahi, Alireza and Taji, Hossein and Beneyto, Mar{\'\i}a Jos{\'e} Belda and Affanni, Antonio and Atienza, David},
  journal={IEEE Transactions on Circuits and Systems for Artificial Intelligence},
  year={2024},
  publisher={IEEE}
}

@article{frey2026biogap,
  title={BioGAP-Ultra: A modular edge-AI platform for wearable multimodal biosignal acquisition and processing},
  author={Frey, Sebastian and Spacone, Giusy and Cossettini, Andrea and Guermandi, Marco and Schilk, Philipp and Benini, Luca and Kartsch, Victor},
  journal={IEEE transactions on biomedical circuits and systems},
  year={2026},
  publisher={IEEE}
}

@inproceedings{meier2024robust,
  title={Robust heart rate detection via multi-site photoplethysmography},
  author={Meier, Manuel and Holz, Christian},
  booktitle={2024 46th Annual International Conference of the IEEE Engineering in Medicine and Biology Society (EMBC)},
  pages={1--4},
  year={2024},
  organization={IEEE}
}

@article{wang2026reusable,
  title={Reusable Modular Wearable Bioelectronics
         for Low-Carbon Task-Adaptive Health Monitoring},
  author={Wang, Xianyu and Feng, Xuyang and
          Wang, Haoyang and Cui, Yujie and
          Liu, Limei and Wang, Binghao},
  journal={ACS Sensors},
  volume={11},
  number={9},
  pages={8671--8681},
  year={2026},
  doi={10.1021/acssensors.6c03131}
}

@article{lin2025modular,
  title={Modular Reconfigurable Approach Toward
         Noninvasive Wearable Body Net for
         Monitoring Sweat and Physiological Signals},
  author={Lin, Bo and Li, Fangqi and Hui, Jianan
          and Xing, Zhe and Fu, Jie and Li, Shuang
          and Shi, Haotian and Liu, Chaoran
          and Mao, Hongju and Wu, Zhenhua},
  journal={ACS Sensors},
  volume={10},
  number={1},
  pages={225--235},
  year={2025},
  doi={10.1021/acssensors.4c02141}
}

@misc{Shimmer,
  title        = {Shimmer Wearable Sensor Platform, Dublin, Ireland and Boston, USA},
  howpublished = {\url{https://www.shimmersensing.com/}},
  note         = {Accessed: 2026-01-07}
}

@article{mendez2025toward,
  title={Toward Detection of Nocturnal Hypoglycemia in People With Diabetes Using Consumer-Grade Smartwatches and a Machine Learning Approach},
  author={Mendez, Camilo and Kaykayoglu, Ceren Asli and B{\"a}hler, Thiemo and K{\"u}nzler, Juri and Lizoain, Aritz and Rothenb{\"u}hler, Martina and Schmidt, Markus H and Laimer, Markus and Witthauer, Lilian},
  journal={Journal of Diabetes Science and Technology},
  pages={19322968251319800},
  year={2025},
  publisher={SAGE Publications Sage CA: Los Angeles, CA}
}

@article{awada2023new,
  title={A new perspective on stress detection: an automated approach for detecting eustress and distress},
  author={Awada, Mohamad and Becerik-Gerber, Burcin and Lucas, Gale and Roll, Shawn and Liu, Ruying},
  journal={IEEE transactions on affective computing},
  volume={15},
  number={3},
  pages={1153--1165},
  year={2023},
  publisher={IEEE}
}

@article{pei2026quantitative,
  title={A quantitative, multimodal wearable bioelectronic device for comprehensive stress assessment and sub-classification},
  author={Pei, Xiaochang and Ghandehari, Anita and Chakoma, Shingirirai and Rajendran, Jerome and Tavares-Negrete, Jorge Alfonso and Esfandyarpour, Rahim},
  journal={Nature Communications},
  volume={17},
  number={1},
  pages={1150},
  year={2026},
  publisher={Nature Publishing Group UK, London}
}

@article{hettiarachchi2019validation,
  title={Validation of Polar OH1 optical heart rate sensor for moderate and high intensity physical activities},
  author={Hettiarachchi, Imali T and Hanoun, Samer and Nahavandi, Darius and Nahavandi, Saeid},
  journal={PloS one},
  volume={14},
  number={5},
  pages={e0217288},
  year={2019},
  publisher={Public Library of Science, San Francisco, CA USA}
}

@article{rantalainen2019reliability,
  title={Reliability and concurrent validity of spatiotemporal stride characteristics measured with an ankle-worn sensor among older individuals},
  author={Rantalainen, T and Pirkola, H and Karavirta, L and Rantanen, T and Linnamo, V},
  journal={Gait \& posture},
  volume={74},
  pages={33--39},
  year={2019},
  publisher={Elsevier}
}

@article{hack2026biocoin,
  title={Biocoin: an open-source wearable platform
         for multiplexed and multimodal biosensing},
  author={Hack, Tyler and Hall, Drew A.},
  journal={npj Biosensing},
  volume={3},
  pages={44},
  year={2026},
  doi={10.1038/s44328-026-00103-z}
}

@article{von2016m3ba,
  title={M3BA: a mobile, modular, multimodal biosignal acquisition architecture for miniaturized EEG-NIRS-based hybrid BCI and monitoring},
  author={von L{\"u}hmann, Alexander and Wabnitz, Heidrun and Sander, Tilmann and M{\"u}ller, Klaus-Robert},
  journal={IEEE Transactions on Biomedical Engineering},
  volume={64},
  number={6},
  pages={1199--1210},
  year={2016},
  publisher={IEEE}
}

@misc{INA236,
  author       = {{Texas Instruments}},
  title        = {{INA236 48-V, 16-Bit, Ultra-Precise, Current, Voltage, and Power Monitor With an I2C Interface}},
  howpublished          = {https://www.ti.com/lit/gpn/INA236},
  note         = {Accessed: 2026-08-17}
}

@misc{datwyler_dry_electrodes,
  title        = {Customized and Standard Dry Electrodes, Datwyler, Altdorf, Switzerland},
  howpublished = {\url{https://datwyler.com/}},
  note         = {Accessed: 2026-08-20},
}

@misc{SH1107,
  author       = {{Sino Wealth Electronic}},
  title        = {{SH1107: 128 x 128 Dot Matrix OLED/PLED
                   Segment/Common Driver with Controller}},
  howpublished = {Datasheet, Version 2.1},
  note         = {Accessed: 2026-08-20}
}

@article{salami2026senswear,
  title={SensWear: An Open, Modular, and AI-Ready Wearable Platform},
  author={Salami, Dariush and Salami, Behzad and Yigitler, Huseyin},
  journal={arXiv preprint arXiv:2609.35777},
  year={2026}
}

@misc{Plux,
  title        = {PLUX Wireless Biosignals S.A., Lisbon, Portugal},
  howpublished = {\url{https://www.pluxbiosignals.com/}},
  note         = {Accessed: 2026-11-12}
}

@article{roddiger2025openearable,
  title={Openearable 2.0: Open-source earphone platform for physiological ear sensing},
  author={R{\"o}ddiger, Tobias and K{\"u}ttner, Michael and Lepold, Philipp and King, Tobias and Moschina, Dennis and Bagge, Oliver and Paradiso, Joseph A and Clarke, Christopher and Beigl, Michael},
  journal={Proceedings of the ACM on Interactive, Mobile, Wearable and Ubiquitous Technologies},
  volume={9},
  number={1},
  pages={1--33},
  year={2025},
  publisher={ACM, New York, NY, USA}
}

@inproceedings{zhou2023one,
  title={One ring to rule them all: An open source smartring platform for finger motion analytics and healthcare applications},
  author={Zhou, Hao and Lu, Taiting and Liu, Yilin and Zhang, Shijia and Liu, Runze and Gowda, Mahanth},
  booktitle={Proceedings of the 8th ACM/IEEE Conference on Internet of Things Design and Implementation},
  pages={27--38},
  year={2023}
}

@misc{empatica_embraceplus,
    author       = {{Empatica Inc.}},
    title        = {{EmbracePlus}: Wearable Device for Continuous Health Monitoring},
    howpublished = {\url{https://www.empatica.com/embraceplus/}},
    note         = {Accessed: 2026-11-12}
}

@article{Sienko2018SensoryAugmentation,
  author  = {Sienko, Kathleen H. and Seidler, Rachael D. and
             Carender, Wendy J. and Goodworth, Adam D. and
             Whitney, Susan L. and Peterka, Robert J.},
  title   = {Potential Mechanisms of Sensory Augmentation Systems on
             Human Balance Control},
  journal = {Frontiers in Neurology},
  year    = {2018},
  volume  = {9},
  note    = {Art. no. 944},
  doi     = {10.3389/fneur.2018.00944}
}

@article{Lee2012BalanceTrainer,
  author  = {Lee, Beom-Chan and Kim, Jeonghee and Chen, Shu and
             Sienko, Kathleen H.},
  title   = {Cell Phone Based Balance Trainer},
  journal = {Journal of NeuroEngineering and Rehabilitation},
  year    = {2012},
  volume  = {9},
  note    = {Art. no. 10},
  doi     = {10.1186/1743-0003-9-10}
}

@article{Anctil2022VibrotactileFeedback,
  author  = {Anctil, No{\'e}mie and Malenfant, Zachary and
             Cyr, Jean-Philippe and Turcot, Katia and Simoneau, Martin},
  title   = {Less Vibrotactile Feedback Is Effective to Improve Human
             Balance Control during Sensory Cues Alteration},
  journal = {Sensors},
  year    = {2022},
  volume  = {22},
  number  = {17},
  note    = {Art. no. 6432},
  doi     = {10.3390/s22176432}
}

@article{elgendi2016,
  author  = {Elgendi, Mohamed},
  title   = {Optimal signal quality index for photoplethysmogram signals},
  journal = {Bioengineering},
  volume  = {3},
  number  = {4},
  year    = {2016},
  note    = {Art. no. 21},
  doi     = {10.3390/bioengineering3040021},
  url     = {https://doi.org/10.3390/bioengineering3040021}
}

@article{fallow2013,
  author  = {Fallow, B. A. and Tarumi, T. and Tanaka, H.},
  title   = {Influence of skin type and wavelength on light wave reflectance},
  journal = {Journal of Clinical Monitoring and Computing},
  volume  = {27},
  number  = {3},
  pages   = {313--317},
  year    = {2013},
  doi     = {10.1007/s10877-013-9436-7},
  url     = {https://doi.org/10.1007/s10877-013-9436-7}
}

@article{fine2021,
  author  = {Fine, Jesse and Branan, Kimberly L. and Rodriguez, Andres J. and Boonya-ananta, Tananant and {Ajmal} and Ramella-Roman, Jessica C. and McShane, Michael J. and Cot{\'e}, Gerard L.},
  title   = {Sources of inaccuracy in photoplethysmography for continuous cardiovascular monitoring},
  journal = {Biosensors},
  volume  = {11},
  number  = {4},
  year    = {2021},
  note    = {Art. no. 126},
  doi     = {10.3390/bios11040126},
  url     = {https://doi.org/10.3390/bios11040126}
}

@article{hartmann2019,
  author  = {Hartmann, Vera and Liu, Haipeng and Chen, Fei and Qiu, Qian and Hughes, Stephen and Zheng, Dingchang},
  title   = {Quantitative comparison of photoplethysmographic waveform characteristics: Effect of measurement site},
  journal = {Frontiers in Physiology},
  volume  = {10},
  year    = {2019},
  note    = {Art. no. 198},
  doi     = {10.3389/fphys.2019.00198},
  url     = {https://doi.org/10.3389/fphys.2019.00198}
}

@article{Holm1979,
  author  = {Holm, S.},
  title   = {A simple sequentially rejective multiple test procedure},
  journal = {Scandinavian Journal of Statistics},
  volume  = {6},
  number  = {2},
  pages   = {65--70},
  year    = {1979},
  doi     = {10.2307/4615733},
  url     = {https://www.jstor.org/stable/4615733}
}

@article{rehman2024,
  author  = {Rehman, Rana Zia Ur and Chatterjee, Meenakshi and Manyakov, Nikolay V. and Daans, Melina and Jackson, Amanda and O'Brisky, Andrea and Telesky, Tacie and Smets, Sophie and Berghmans, Pieter-Jan and Yang, Dongyan and Reynoso, Elena and Lucas, Molly V. and Huo, Yanran and Thirugnanam, Vasanth T. and Mansi, Tommaso and Morris, Mark},
  title   = {Assessment of physiological signals from photoplethysmography sensors compared to an electrocardiogram sensor: A validation study in daily life},
  journal = {Sensors},
  volume  = {24},
  number  = {21},
  year    = {2024},
  note    = {Art. no. 6826},
  doi     = {10.3390/s24216826},
  url     = {https://doi.org/10.3390/s24216826}
}

@article{scardulla2020,
  author  = {Scardulla, Francesco and D'Acquisto, Leonardo and Colombarini, Raffaele and Hu, Sijung and Pasta, Salvatore and Bellavia, Diego},
  title   = {A study on the effect of contact pressure during physical activity on photoplethysmographic heart rate measurements},
  journal = {Sensors},
  volume  = {20},
  number  = {18},
  year    = {2020},
  note    = {Art. no. 5052},
  doi     = {10.3390/s20185052},
  url     = {https://doi.org/10.3390/s20185052}
}

@InProceedings{pmlr-v259-carter25a,
  title = 	 {wav2sleep: A Unified Multi-Modal Approach to Sleep Stage Classification from Physiological Signals},
  author =       {Carter, Jonathan F. and Tarassenko, Lionel},
  booktitle = 	 {Proceedings of the 4th Machine Learning for Health Symposium},
  pages = 	 {186--202},
  year = 	 {2025},
  editor = 	 {Hegselmann, Stefan and Zhou, Helen and Healey, Elizabeth and Chang, Trenton and Ellington, Caleb and Mhasawade, Vishwali and Tonekaboni, Sana and Argaw, Peniel and Zhang, Haoran},
  volume = 	 {259},
  series = 	 {Proceedings of Machine Learning Research},
  month = 	 {15--16 Dec},
  publisher =    {PMLR},
  url = 	 {https://proceedings.mlr.press/v259/carter25a.html}
}

@article{liu2023sleep,
  author  = {Liu, Po-Kang and Ting, Nettie and
             Chiu, Hung-Chih and Lin, Yu-Cheng and
             Liu, Yu-Ting and Ku, Bo-Wen and
             Lee, Pei-Lin},
  title   = {Validation of photoplethysmography- and
             acceleration-based sleep staging in a
             community sample: comparison with
             polysomnography and Actiwatch},
  journal = {Journal of Clinical Sleep Medicine},
  volume  = {19},
  number  = {10},
  pages   = {1797--1810},
  year    = {2023},
  doi     = {10.5664/jcsm.10690}
}

@inproceedings{shimazaki2018pressure,
  author    = {Shimazaki, Takunori and Kuwahara, Yuzu and
               Kimoto, Masaya and Hara, Shinsuke and
               Yomo, Hiroyuki},
  title     = {Effect of Position and Fastening Belt
               Pressure on the Accuracy of {PPG}-Based
               Heart Rate Sensor},
  booktitle = {2018 40th Annual International Conference
               of the IEEE Engineering in Medicine and
               Biology Society (EMBC)},
  year      = {2018},
  pages     = {4323--4326},
  doi       = {10.1109/EMBC.2018.8513333}
}

@article{chang2018sleepguard,
  title={SleepGuard: Capturing rich sleep information using smartwatch sensing data},
  author={Chang, Liqiong and Lu, Jiaqi and Wang, Ju and Chen, Xiaojiang and Fang, Dingyi and Tang, Zhanyong and Nurmi, Petteri and Wang, Zheng},
  journal={Proceedings of the ACM on Interactive, Mobile, Wearable and Ubiquitous Technologies},
  volume={2},
  number={3},
  pages={1--34},
  year={2018},
  publisher={ACM, New York, NY, USA}
}

@article{posada2020innovations,
  title={Innovations in electrodermal activity data collection and signal processing: A systematic review},
  author={Posada-Quintero, Hugo F and Chon, Ki H},
  journal={Sensors},
  volume={20},
  number={2},
  pages={479},
  year={2020},
  publisher={MDPI}
}

@article{karolcik2023multisite,
  author  = {Karolcik, Stefan and Ming, Damien K. and
             Yacoub, Sophie and Holmes, Alison H. and
             Georgiou, Pantelis},
  title   = {A Multi-Site, Multi-Wavelength {PPG} Platform
             for Continuous Non-Invasive Health Monitoring
             in Hospital Settings},
  journal = {IEEE Transactions on Biomedical Circuits
             and Systems},
  year    = {2023},
  volume  = {17},
  number  = {2},
  pages   = {349--361},
  doi     = {10.1109/TBCAS.2023.3254453}
}



\end{document}